\documentclass[12pt]{amsart}
\renewcommand{\i}{\item}
\usepackage{enumerate}
\usepackage{setspace}
\usepackage{times}
\usepackage{pgfplots}
\usepackage[T1]{fontenc}
\pgfplotsset{compat = newest}
\usetikzlibrary{positioning, arrows.meta}
\usepgfplotslibrary{fillbetween}
\usepackage{amsmath}
\newcommand{\be}{\begin{equation}}
\newcommand{\ee}{\end{equation}}
\newcommand{\bes}{\begin{equation*}}
\newcommand{\ees}{\end{equation*}}
\newcommand{\bea}{\begin{eqnarray}}
\newcommand{\eea}{\end{eqnarray}}
\newcommand{\beas}{\begin{eqnarray*}}
\newcommand{\eeas}{\end{eqnarray*}}
\newcommand{\bi}{\begin{itemize}}
\newcommand{\ei}{\end{itemize}}
\renewcommand{\i}{\item}

\usepackage[foot]{amsaddr}
\usepackage{graphics}
\usepackage{makebox}
\usepackage{tkz-graph}
\usepackage{rotating}
\usetikzlibrary{calc}
\usetikzlibrary{positioning}
\usepackage{tikz}
\usepackage{graphicx}  
\usepackage{placeins}
\usepackage{booktabs}

\usepackage{color}
\newtheorem{thm}{Theorem}
\newtheorem{cor}{Corollary}
\newtheorem{lem}{Lemma}

\theoremstyle{definition}
\newtheorem{defn}{Definition}

\newcommand{\norm}[1]{\left\Vert#1\right\Vert}

\newcommand{\Real}{\mathbb R}
\newcommand{\eps}{\varepsilon}

\newcommand{\A}{\mathcal{A}}

\newcommand{\fn}{\footnote}

\newcommand{\fto}{\rightarrow}
\newcommand{\sm}{\setminus}

\newcommand{\F}{\mathcal{F}}

\newcommand{\I}{\mathcal{I}}
\newcommand{\J}{\mathcal{J}}
\renewcommand{\S}{\mathcal{S}}
\renewcommand{\d}{\delta}

\newcommand{\x}{\underline{x}}

\renewcommand{\t}{\tilde}
\renewcommand{\b}{\bar}
\renewcommand{\u}{\underline}

\newcommand{\ud}{\underline{\d}}

\newcommand{\R}{\mathcal{R}}
\newcommand{\D}{\mathcal{D}}

\begin{document} 

\title[Revisiting Shapley and Shubik (1971) via Nash (1953)]{Revisiting Shapley and Shubik (1971) via Nash (1953): A Refinement of the Core in the Assignment Game} 

\date{\today}

\author{Dilip Abreu$^*$}\address{$^*$New York University; dilip.abreu@nyu.edu}
\author{Mihai Manea$^\dagger$} \address{$^\dagger$Stony Brook University;  mihai.manea@stonybrook.edu}

\maketitle

\begin{abstract}\hyphenpenalty=10000
We refine the assignment game core from Nash's (1953) complementary perspectives. The refinement excludes stable payoffs  vulnerable to legitimate objections. 
An objection is legitimate if the objector gains under every rematching that preserves other matched players' payoffs except one and assigns her the most equitable stable payoff in the remaining single-match subgame.
  Two operators clear each side's objections through minimal payoff increases without creating objections on the other. They yield a finite algorithm and characterize the refinement's complete lattice structure. Limit payoffs of refined subgame perfect equilibria in a demand game with a bargaining endgame coincide with the refined core.
     \end{abstract} 
 \

 
\thispagestyle{empty}

\section{Introduction}\label{sec:intro}

Recall the assignment game of Shapley and Shubik (1971). The set of players $N$ is partitioned into two ``sides'' $I$ and $J$ (buyers and sellers, men and women, and so on), and each player can   match with at most one player on the opposite side. A \emph{match} $(i,j)$ between $i \in I$ and  $j \in J$ creates a value $a_{ij} \geq 0$, which $i$ and $j$ share.  A \emph{matching} specifies a set of disjoint pairs in $I\times J$ that get matched, with the possibility that some players remain unmatched. A payoff profile $v=(v_k)_{k\in N}$ is \emph{stable} if it assigns  nonnegative payoffs to all players, it is not vulnerable to  \emph{blocking} by pairs ($v_i+v_j\geq a_{ij}$ for all $(i,j)\in I\times J$), and it is \emph{feasible} under some matching. Feasibility requires that matched pairs $(i,j)$ share the value $a_{ij}$ ($v_i+v_j=a_{ij}$), while unmatched players $k$ get zero payoff ($v_k=0$).
  Let $\S$ denote the set of stable payoff profiles. 

A matching is \emph{efficient} if it maximizes the   sum of matched pairs' values. 
Every stable payoff profile is feasible under all efficient matchings (and no others). 
 Moreover, $\S$ constitutes the \emph{core} of a cooperative game with transferable utility in which the worth of every coalition equals the maximum total value over all matchings among   members of that coalition. For simplicity, 
 we assume that every coalition has a unique efficient matching, which implies that all match values $a_{ij}$ are positive. Let $\eta$ denote the efficient matching of $N$, and $U$ the set of players not matched under $\eta$. Given that every match creates positive value, all players in $U$ must be on the same side of the market. 

Shapley and Shubik showed that  $\S$  is  a complete lattice with respect to the partial order $\geq_I$ on stable payoffs derived from Pareto dominance for players in $I$. Thus, there is an $I$-optimal   stable payoff $\b v^I$,  which is most favorable across $\S$ to players in $I$ (and least favorable to $J$),   and a $J$-optimal stable payoff $\b v^J$ at the other extreme. 
 
The core $\S$ is often too large to yield a sharp payoff prediction.  One can see this starkly when  $I$ and $J$ are singletons: $I=\{1\},J=\{2\}$. In this case, $\S$  consists of every division  of  $a_{12}$. It is natural to look for an equitable selection. The equal split   $v_1=v_2=a_{12}/2$ is an uncontroversial choice here.

Our goal  is to investigate  refinements of $\S$  in the spirit of the Nash (1953) Program, where an idealized, or \emph{cooperative}, solution is also supported by a \emph{non-cooperative}  mechanism whose Nash equilibria---possibly refined as in Nash's demand game---yield outcomes that mirror this solution. These dual perspectives   reinforce each other. Our motivation echoes Shapley and Shubik's own assessment of the core.
As they note in their abstract,  ``a critique of the core solution reveals an insensitivity to some of the bargaining possibilities inherent in the situation, and indicates that further analysis would be desirable using other game-theoretic solution concepts.''

A basic desideratum for our cooperative solution is equity: if $i \in I$ matches with $j \in J$, then $v_i = v_j = a_{ij}/2$. 
However,  unconstrained equity ignores the outside options provided by alternative matches when there are competing players on either side of the market, and  is generally  incompatible with stability.

In a seminal contribution integrating stability and equity desiderata, Rochford (1984) proposed a refinement of $\S$ based on a natural extension of the \emph{Nash (1950) bargaining solution} to the assignment game.
For a candidate solution $v$, player $k$'s \emph{disagreement payoff} (or ``outside option'') is given  by the best available alternative match:
\bes o_k(v)=\max \{ \max(a_{kl}-v_{l},0) \mid l \in L \sm \{\eta(k)\}\},\ees
where $L$ denotes the set of players on the opposite side from $k$ (and $\max \emptyset=0$).
Rochford's refinement $\S^R$ requires that for any solution $v$, every pair $(i,j)$ matched under $\eta$ divide  $a_{ij}$ according to Nash bargaining relative to the outside options $(o_i(v),o_j(v))$. 
Formally,
 \bes
\S^R=\left\{ v\in \S \mid  \forall k\in N \sm U: v_k = o_k(v)+ \frac{a_{k\eta(k)}-o_k(v)-o_{\eta(k)}(v)}{2} \right\}.
\ees
 Together with results of   Roth and Sotomayor (1988) and Driessen (1998), Rochford's analysis establishes that $\S^R$ is a   complete lattice and coincides with  the kernel of the associated cooperative game.\footnote{The solution has regained attention more recently: it was
re-derived by Cook and Yamagishi (1992) and Kleinberg and Tardos (2008),
with follow-up papers including Azar et al.\ (2009), Azar et al.\ (2010),
Bateni et al.\ (2010) and Bayati et al.\ (2015).}

\enlargethispage{\baselineskip}
Rochford's solution splits the difference: outside options shift the division within an efficient match, even when exercising them is not a credible threat. An alternative that gives precedence to equity is to impose equal division to the maximum extent permitted by stability. A player then receives more than half of the value of her efficient match only if the threat to exercise her outside option is credible, that is, only if the outside option is ``binding.'' This leads to the following refinement of $\S$, in the spirit of Rochford's fixed-point approach:
\bes \S^*=\left\{ v\in \S \mid \forall k\in N \sm U: v_k  > \frac{ a_{k\eta(k)}}{2}  \implies v_k= o_k(v) \right\}.\ees
The principle that favorable deviations from equal split should be justified by binding outside options is also expressed in the bargaining models of  Elliott and Nava (2019), Ho and Lee (2019) and Talam\`as (2026).\fn{Moldovanu (1990, 1993) introduced a general class of solutions $v$ for which the division within each efficient match $(i,j)$ depends only on the match value $a_{ij}$ and the outside options $(o_i(v),o_j(v))$. While his analysis does not privilege any particular solution, $\S^*$ is a special case (as is $\S^R$), and his results imply that $(\S^*,\geq_I)$ is a complete lattice. Equilibria in Elliott and Nava's (2019) random-proposer bargaining model belong to the core only in a restricted class of assignment games. Ho and Lee's (2019) model of bargaining with threat of replacement does not nest the assignment game because it assumes that a hospital acting as an insurer's outside option maintains its other agreements when it replaces a network hospital. Talam\`as (2026) focuses on coalitional bargaining and implicitly works in a steady-state market.\label{fnmol}}

\emph{Single-match assignment games}---in which either $|I|=1$
or $|J|=1$---are a building block and test case for our analysis.
 In such a game with $ I=\{1\},J=\{2,\ldots,n\}$ and
$a_{12}> a_{13}\ge \ldots \ge a_{1n}$, the set of stable payoffs is
\bes \S=\left\{ v\mid v_1\in [ a_{13},a_{12}], v_2=a_{12}-v_1, v_k=0 \text{ for } k\geq 3\right\} \ees (for $n=2$,   set $a_{13}=0$).
In this class of games, Rochford's  solution is   uniquely given by $v_1 = (a_{12}+a_{13})/2, v_2=(a_{12}-a_{13})/2$, and $v_k=0$  for $ k\geq 3$, whereas $\S^*$ consists of the single payoff $\omega$ given by
\be\label{OOPf} \omega_1=\max\left(\frac{a_{12}}{2},a_{13}\right),~\omega_2=a_{12}-\omega_1, \omega_k=0 \text{ for } k\geq  3. \ee
Player 1's outside option $a_{13}$ affects the division of $a_{12}$ only if it exceeds the equal split.


Since $\S^R$ coincides with the kernel, it admits the non-cooperative interpretations proposed for general games by Serrano (1997) and Chang and Hu (2017).
  In both models, 
  payoffs are determined by the worths of arbitrary coalitions, not by direct bargaining  over match values, and outside options are triggered exogenously rather than by choice. In contrast, commonly used bargaining protocols in single-match assignment games are incompatible with $\S^R$, and instead implement $\S^*$.
Under random matching (Rubinstein and Wolinsky 1990), strategic matching (Manea 2018) and the random-proposer protocol (Elliott and Nava 2019),
Markov perfect equilibria (MPEs) converge to the $\S^*$ outcome in \eqref{OOPf} as players become patient.  This prediction is known as the   \emph{outside option principle (OOP)}.\fn{The OOP was studied by Binmore, Shaked and Sutton (1989) in   a model in which the outside option was given exogenously and not in the form of another potential strategic partner.}
Thus, in single-match assignment games, $\S^*$ provides a sharp refinement of the set of stable payoffs that abides by the precepts of the Nash Program.
Abreu and Manea (2026) provide further support for the OOP under subgame perfect equilibrium   refinements weaker than Markov behavior. 
Binmore, Shaked and Sutton (1989) also report experimental evidence that the OOP predicts subjects' agreements better than the ``split-the-difference'' rule underlying Rochford's solution.

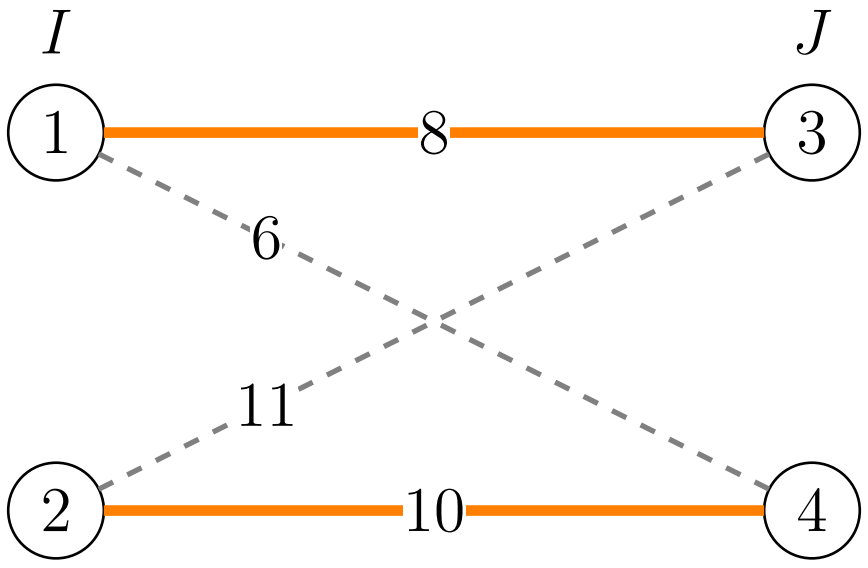
\begin{figure}[t]
  \begin{tikzpicture}[xscale=2]
 \SetUpEdge[lw         = 1pt,
            color      = orange,
            labelcolor = white]
  \SetGraphUnit{2.5}
  \tikzset{VertexStyle/.append  style={fill}, inner sep=0}
   \SetVertexMath
    \Vertex[L=1]{1}  ;
    \node [ above = 0.2 cm and 0 cm of 1](label){$I$};
     \SO[L=2](1){2}  ;
          \EA[L=3](1){3} ;
          \node [ above = 0.2 cm and 0 cm of 3](label){$J$};
                    \SO[L=4](3){4} ;
  \Edge[lw=2pt,label=$8$](1)(3)
  \Edge[lw=2pt,label=$10$](2)(4)
  \tikzset{EdgeStyle/.style={dashed}}
  \Edge[color=gray,style={pos=0.25},label=$11$](2)(3)
  \Edge[color=gray,style={pos=0.25},label=$6$](1)(4)
\end{tikzpicture}
\caption{A $2\times 2$ assignment game.}\label{810}
\end{figure}

Although suitable for single-match games, the refinement $\S^*$ is not fully satisfactory in slightly more complicated games.
We   illustrate some of the relevant considerations   in the    example from Figure~\ref{810}, where 
$I=\{1,2\},J=\{3,4\}$ and $a_{13}= 8, a_{24}=10, a_{14}=6, a_{23}=11$. Here, the efficient matching pairs 1 with 3, and 2 with 4.

Consider the   payoff  profile $(v_1,v_2,v_3,v_4)=(2,5,6,5)\in \S^*$.  Player 1 could   ``refuse to play ball'' and point out  to players 2 and  3 that they are   able to obtain their   proposed payoffs    by matching with each other ($v_2+v_3=a_{23}$). Once the match $(2,3)$ forms, players 1 and 4 need to reach an agreement, and   an equal division seems reasonable. Player 1 would then receive  $a_{14}/2=3>v_1$. However, player 1 might not have the power to specify the rematching. Perhaps players 2 and 4 will maintain their match, isolating player 1 with player 3 in a  two-player subgame. But in this case too, player 1 obtains a higher payoff, $a_{13}/2= 4$. 
Player 1 is thus better off in either scenario, so her objection is legitimate.

Now consider   $w=(3.5, 6.5, 4.5, 3.5)\in \S^*$.
Here the same argument is less compelling. If players 2 and 3 rematch and receive their proposed payoffs $(6.5, 4.5)$, then player 1 is left with player 4, and an equal split yields $a_{14}/2=3<w_1$. Player 1 gains only if players 2 and 4 maintain their match instead, leaving her with player 3 and a payoff of $a_{13}/2=4>w_1$. Should she be able to insist on this scenario? If objecting players could specify the rematching, then every matched player could insist on being isolated with her efficient partner and the players in $U$. A payoff profile that withstands all such objections must assign every efficiently matched pair its $\S^*$ payoffs in the resulting single-match game. These payoffs are in general unstable: in the example, $(4,5,4,5)$ is blocked by the pair $(2,3)$. Allowing a player to select the rematching is too permissive and ignores the alternative matching possibilities available to an objecting player's efficient partner.


We therefore require objections to be robust to the choice of rematching. As in the example, an objection by a player $i\in I\sm U$ to a payoff $v\in\S$ isolates $i$ with a  player $j\in J\sm U$ and the players in $U$. The other players matched under $\eta$ rematch and retain their payoffs under $v$, and $i$ receives her $\S^*$ payoff in the single-match game with $j$ and the players in $U$.
  The objection is legitimate if this payoff exceeds $v_i$ in \emph{every} such rematching. This approach privileges the original $v$ and avoids extreme deterrents based on distant payoff adjustments. Our main refinement $\S^{**}$ consists of the stable payoffs to which no player in $N\sm U$ has a legitimate objection. It thus embodies the principle of \emph{equity subject to no objections}.

\begin{figure}[t]
  \IfFileExists{S_fig2_latex-2.png}{\includegraphics[width=.55\textwidth]{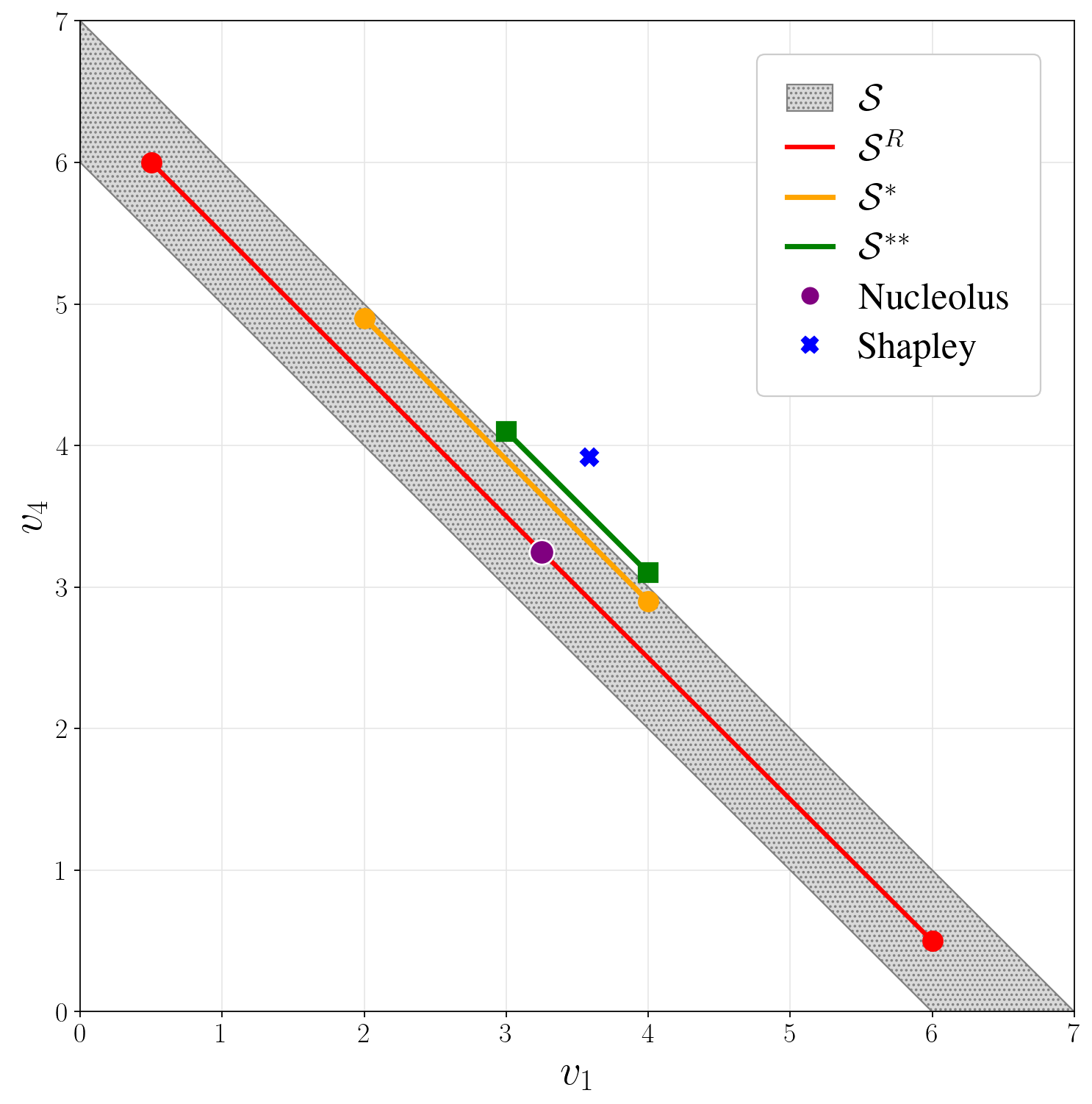}}{\fbox{\parbox[c][1.6in][c]{.55\textwidth}{\centering Figure 2 image unavailable}}}
 \caption{Projection of the four solution concepts, along with  the nucleolus and the Shapley value, on the $(v_1,v_4)$ plane ($\S^*$ and $\S^{**}$ segments are offset from the line $v_1+v_4=7$ for visibility).}
\label{S**fig3}
\end{figure}

Figure~\ref{S**fig3} compares  the core, Rochford's solution,   our two refinements,
 the Shapley (1953) value and the nucleolus (Schmeidler 1969)  for the assignment game in Figure~\ref{810}.
The nucleolus belongs to the kernel $\S^R$, whereas the Shapley value lies
outside the core.

We begin our analysis of $\S^{**}$ by constructing a \emph{t\^atonnement process} that maps any stable payoff $v\in\S$ to a payoff in $\S^{**}$. The process iteratively increases the payoffs of players on one side of the market to clear their legitimate objections
through calibrated adjustments that do not create
 new legitimate objections on the other side. Once one side is free of  objections, the process clears those of the other side, terminating at a stable payoff to which no player has a legitimate objection.

If an objecting player $i\in I\sm U$ has an efficient partner whose stability constraints with all other matched players on side $I$ are slack, a rematching necessarily isolates $i$ with her efficient partner and the players in $U$. Otherwise, the efficient partner of $i$ has a binding stability constraint with another matched player $i'$, and the two can be rematched at their current payoffs. The efficient partner of $i'$ can be similarly rematched, and so on. We call such a sequence a \emph{rematching chain}, and the players $j\in J\sm U$ with whom $i$ can be isolated in a single-match game her \emph{residual partners}.

Increasing the payoff of an objector $i$ requires an equal reduction in the payoff of her efficient partner to maintain \emph{feasibility}. To preserve \emph{stability}, the transfer must be propagated one for one along all rematching chains anchored at $i$. As $i$'s payoff increases, previously slack stability constraints may become binding, expanding the set of chains along which transfers are required. We introduce a player-targeted operator $F^i$ that clears $i$'s objection through the smallest such adjustment, while preserving stability and creating no new  objections on side $J$.

The reason this procedure does not merely switch the problem from side $I$   to side $J$   is a fundamental \emph{asymmetry of objections}.
For any $j\in J\sm U$, the core requires $v_i+v_j$ to be at least the sum of the $\S^*$ payoffs of $i$ and $j$ in their single-match game. If $i$ has a legitimate objection and $j$ is a residual partner, then $v_i$ falls short of $i$'s $\S^*$ payoff, so $v_j$ must exceed $j$'s $\S^*$ payoff by at least as much. Player $j$  can therefore absorb the corresponding reduction without acquiring a legitimate objection herself.
We derive a formula for $F^i$   in terms of marginal contributions.
For any $j\in J\sm U$, every stable payoff $v$ satisfies $v_i+v_j\leq M_{ij}$, where $M_{ij}$ is the marginal contribution of the pair $(i,j)$ to the coalition $N\sm U$, with equality if and only if $j$ is a residual partner of $i$.
  Let $\theta_{ij}$ denote $i$'s $\S^*$ payoff in the corresponding single-match game. If $i$ does not object to a stable payoff $w\geq_I v$, then $i$ has a residual partner $j$ at $w$ such that $w_i\geq\theta_{ij}$ and $w_i=M_{ij}-w_j\geq M_{ij}-v_j$. Thus, $i$ needs a payoff of at least $\min_{j\in J\sm U}\max(M_{ij}-v_j,\theta_{ij})$ to clear her objection. The operator $F^i$ assigns $i$ exactly this amount. Each matched player $j$ on the opposite side receives $\min(v_j,M_{ij}-F_i^i(v))$, the largest payoff that does not exceed $v_j$ and is consistent with the bound $M_{ij}$ on her joint payoff with $i$.

      Cycling the mappings $F^i$ over $i\in I\setminus U$ increases the payoffs of players in $I$ step by step, as   remaining objections shift.
  This one-sided process terminates in a finite number of steps from every stable payoff, and yields an operator $\Phi^I$ that clears all objections on side $I$. As with $F^i$, the increase is minimal: $\Phi^I(v)$ is the $\geq_I$-least stable payoff that $\geq_I$-dominates $v$ and to which no player in $I$ objects. With $\Phi^J$ defined symmetrically, applying $\Phi^I$ and then $\Phi^J$, once each, maps any stable payoff into $\S^{**}$. In particular, $\S^{**}$ is nonempty. Since neither operator changes objection-free payoffs, the composition $\Phi^J\circ\Phi^I$ projects $\S$ onto $\S^{**}$, and $\S^{**}$ equals its set of fixed points.

Our construction establishes that, like $\S$, the refinement
$\S^{**}$ is a complete lattice, with meet and join characterized
in terms of $\Phi^I$ and $\Phi^J$, and $I$-optimal and
$J$-optimal payoffs given by $\Phi^J(\b v^I)$ and
$\Phi^I(\b v^J)$, respectively.\footnote{Since $\Phi^I$
and $\Phi^J$ are isotone, Tarski's (1955) fixed-point
theorem offers an alternative route to the lattice structure
of $\S^{**}$. Our constructive approach delivers more: explicit formulae for the lattice operations, the extreme elements and the minimal payoff increases that clear objections,
together with an intuitive finite algorithm for computing payoffs in $\S^{**}$.}
This lattice structure is intrinsic to $\S^{**}$ rather
than inherited from $\S$: $(\S^{**},\ge_I)$  need not be a
sublattice of $(\S,\ge_I)$, and its meet and join are
more complex than the componentwise ones of $(\S,\ge_I)$.

Following the Nash Program, we confirm that our cooperative refinement $\S^{**}$ mirrors the equilibrium payoffs of a simple non-cooperative game. 
The game consists of a \emph{demand} phase followed  (potentially) by a \emph{bargaining} phase.
Players submit demands in discrete rounds until they reach a single-match game (or no more matches are possible). The remaining players then bargain under a standard protocol. Payoffs are discounted by $\d<1$ between rounds and by an additional factor $\beta<1$ upon the transition to bargaining.

Earlier non-cooperative 
treatments of the assignment game, by Kamecke (1989) and P\'erez-Castrillo and Sotomayor 
(2002), devise mechanisms that implement the core or its   side-optimal payoffs. The novelty of our non-cooperative approach is the interplay between the demand phase and the bargaining endgame that ensues if a single-match subgame is reached. This sharpens the 
implementable set from $\S$ to $\S^{**}$. 
A player who increases her demand risks being left unmatched or relegated to bargaining. 
The prospect of equal split or, more generally, of the $\S^*$ payoffs in the resulting single-match game disciplines demands. The bargaining endgame presents an opportunity when payoffs are unduly low and poses a threat when payoffs are favorable.


We consider subgame perfect equilibria (SPEs) satisfying three refinements: pure strategies in the demand phase, no delay and Markov behavior in the bargaining phase. As $(\d,\beta)\fto (1,1)$, the limit payoffs of such equilibria belong to 
  $\S^{**}$.
Conversely, for any $\beta<1$, every payoff in $\S^{**}$ that is positive for all players matched under $\eta$ 
is the payoff of an SPE satisfying the refinements when $\d$ is sufficiently close to 1. Since these payoffs are dense in $\S^{**}$, every payoff in $\S^{**}$ is a limit of such equilibrium payoffs as frictions vanish.

The   paper proceeds as follows. Section~\ref{sec:prelim} reviews the assignment game and     the core's lattice structure.    
    Section~\ref{sec:Sstarstar} defines $\S^{**}$ and establishes preliminary results, including the asymmetry of objections and the marginal contribution bound that characterizes residual pairs. Section~\ref{sec:perturbations} constructs our operators
and t\^atonnement process
and derives the lattice and fixed-point characterizations of
$\S^{**}$. 
     Section~\ref{sec:structure}
     examines further structural properties  of $\S^{**}$. 
  In   Section~\ref{sec:implementation}, we provide the non-cooperative implementation. Section~\ref{sec:conclusion} offers concluding remarks. Omitted proofs   appear in the Appendix.

\section{Preliminaries}\label{sec:prelim} Let $N$ denote the finite set of players, which is partitioned into two nonempty market sides, $I$ and $J$. Suppose a \emph{match} $(i,j)\in I\times J$ can generate a \emph{value} $a_{ij}\geq 0$. It will be convenient to write $a_{ji}=a_{ij}$.

A \emph{matching} is a function $\mu: N \fto N \cup \{\emptyset\}$ such that  for all $(i,j)\in I \times J$, we have $\mu(i)\in J\cup \{\emptyset\}$, $\mu(j)\in I\cup \{\emptyset\}$, and  $\mu(i)=j $ if and only if $ \mu(j)=i$. The condition $\mu(i)=j $ means  that $i$ is \emph{matched with} $j$ under $\mu$, and thus $i$ and $j$ divide the value $a_{ij}$,
while
$\mu(k)= \emptyset$ means that player $k$ is \emph{not  matched} under $\mu$ and receives zero payoff. 
We identify a matching $\mu$ with the set of disjoint matches $\{(i,\mu(i))\mid i\in I,\mu(i)\neq \emptyset\}$. 

We say that a payoff profile $(v_k)_{k\in N}$ is \emph{stable} if the following conditions hold: \begin{enumerate}[(i)]\i $v_k \geq 0$ for all $k\in N$;
\i $v_i+v_j\geq a_{ij}$ for all $(i,j)\in I \times J$;
\i there exists a matching $\mu$ such that $\mu(k)= \emptyset \implies v_k = 0$, and 
$\mu(i)\neq  \emptyset \implies v_i+v_{\mu(i)}= a_{i\mu(i)}$. \label{iiivas}
\end{enumerate}
Let
$\S$ denote the set of stable payoff profiles. 

The \emph{total value} generated by a matching $\mu$ is $\sum_{i\in I, \mu(i)\neq \emptyset} a_{i\mu(i)}$. A matching $\mu$ is a \emph{matching of} a coalition $N'\subseteq N$ if $\mu(k)=\emptyset$ for all $k\in N\sm N'$. The \emph{worth} $W(N')$ of $N'$ is the maximum total value generated by such a matching. A matching of $N'$ attaining this maximum is \emph{efficient for $N'$}, or an \emph{efficient matching of} $N'$. We simply say that a matching is \emph{efficient} if it is efficient for $N$. Recall that $\S$ is the \emph{core} of the \emph{associated cooperative game} with transferable utility, in which the worth of each coalition $N'\subseteq N$ is $W(N')$. We identify a coalition $N'$ with the assignment game restricted to its members, and call it a \emph{single-match game} if $\min(|N'\cap I|,|N'\cap J|)=1$.

We assume that every coalition has a unique efficient matching. This assumption holds for generic match values. It implies that $a_{ij}>0$ for all $(i,j)\in I\times J$, since $a_{ij}=0$ would make both the empty matching and the matching $\{(i,j)\}$ efficient for the coalition $\{i,j\}$. Let $\eta$ denote the efficient matching of $N$.

For any stable payoff profile $v$, summing condition (ii) over the pairs matched under $\eta$ yields $\sum_{k\in N}v_k\geq W(N)$, as payoffs are nonnegative. By condition (iii), this sum equals the total value generated by the matching $\mu$ in that condition, which is at most $W(N)$. Hence, $\mu$ is the unique efficient matching $\eta$. 

Let $U$ denote the set of players \emph{not matched} under 
$\eta$.  Since all match values are positive, either $U\subset I$ or $U\subset J$. For $K\in\{I,J\}$, let $K^*=K\sm U$ denote the set of players in $K$ matched under $\eta$. Let $N^*=I^*\cup J^*$ be the set of all matched players, and let $m:=|I^*|=|J^*|$ denote the number of pairs matched under $\eta$. We say that the players in $N^*$ are \emph{efficiently matched}, call $\eta(k)$ the \emph{efficient partner} of $k\in N^*$, and refer to the pairs matched under $\eta$ as \emph{efficient matches}. Stability thus admits the following characterization.

\begin{lem}A payoff profile $(v_k)_{k\in N}$ is stable if and only if the following two conditions hold jointly: \begin{enumerate}[(i)]\i $v_k \geq 0$ for all $k\in N$, with equality if $k\in U$;
\i $v_i+v_j\geq a_{ij}$ for all $(i,j)\in I \times J$, with equality if $j=\eta(i)$.
\end{enumerate}\label{lemma1}
\end{lem}

Stable payoff profiles can be compared from the perspective of each side of
the market, and the resulting partial orders endow $\S$ with its familiar lattice
structure. By Lemma~\ref{lemma1},
  every $v\in\S$ satisfies the feasibility conditions $v_i+v_{\eta(i)}=a_{i\eta(i)}$ for $i\in I^*$ and $v_u=0$ for $u\in U$. We say that a payoff profile $v\in\Real^N$ is \emph{feasible} if it satisfies these two conditions, and denote by $\F$ the set of feasible payoff profiles; thus $\S\subset\F$. Fix a side $K\in\{I,J\}$, and let $L$ denote the opposite side.

For $v,w\in\F$, write $v\geq_K w$ if $v_k\geq w_k$ for all $k\in K$, and $v>_K w$ if in addition $v\neq w$. Two feasible payoff profiles that agree for players in $K$ must agree for all players, so $\geq_K$ is antisymmetric. Since $\geq_K$ is also reflexive and transitive, it is a partial order on $\F$. Feasibility makes the two orders dual: $v\geq_I w\iff w\geq_J v$ (and likewise for the strict relations), so a result for one side carries over to the other.

The partially ordered set $(\F,\ge_K)$ is a lattice, with join ${\textstyle\bigvee}^{K}$ and meet ${\textstyle\bigwedge}^{K}$ determined componentwise: for any nonempty bounded subset $X\subseteq \F$,
\bes
({\textstyle\bigvee}^{K} X)_k=\sup_{x\in X} x_k \qquad\text{and}\qquad ({\textstyle\bigwedge}^{K} X)_k=\inf_{x\in X} x_k, \qquad \forall  k\in K,
\ees
with the $L$ components pinned down by feasibility: $({\textstyle\bigvee}^{K} X)_l=\inf_{x\in X} x_l$ and $({\textstyle\bigwedge}^{K} X)_l=\sup_{x\in X} x_l$ for all $l\in L$, so that ${\textstyle\bigvee}^{K} X,\, {\textstyle\bigwedge}^{K} X\in \F$. These componentwise operators make no reference to stability and play a special role in the analysis. By construction, ${\textstyle\bigvee}^{I} X={\textstyle\bigwedge}^{J} X$ and ${\textstyle\bigwedge}^{I} X={\textstyle\bigvee}^{J} X$.

As discussed in Shapley and Shubik (1971) and Roth and Sotomayor (1990), for every nonempty $X\subseteq \S$, the profiles ${\textstyle\bigvee}^{K} X$ and ${\textstyle\bigwedge}^{K} X$ are stable. Consequently, $(\S,\geq_K)$ is a sublattice of $(\F,\ge_K)$ and forms a complete lattice.\fn{Recall that for a lattice $(P,\succeq)$ with join ${\textstyle\bigvee}_{P}$ and meet ${\textstyle\bigwedge}_{P}$, a subset $P'$ of $P$ is a \emph{sublattice} if it is closed under the join and meet of $(P,\succeq)$: ${\textstyle\bigvee}_{P}\{a,b\},\ {\textstyle\bigwedge}_{P}\{a,b\}\in P'$ for every $a,b\in P'$. The lattice $(P,\succeq)$ is \emph{complete} if every subset of $P$ has a least upper bound (join) and a greatest lower bound (meet) in $P$.} The join ${\textstyle\bigvee}^{K}_{\S} X$ and the meet ${\textstyle\bigwedge}^{K}_{\S} X$ of $X$ in $(\S,\geq_K)$ are given by the componentwise operators: ${\textstyle\bigvee}^{K}_{\S} X={\textstyle\bigvee}^{K} X$ and ${\textstyle\bigwedge}^{K}_{\S} X={\textstyle\bigwedge}^{K} X$. 

The fact that the join and meet under $(\S,\geq_K)$ are determined componentwise by ${\textstyle\bigvee}^{K}$ and ${\textstyle\bigwedge}^{K}$ is a \emph{special property} of $\S$ and does not, in general, extend to   refinements of $\S$. We   show that our main refinement $\S^{**}$ is also a complete lattice but need not be a \emph{sublattice} of $\S$.

As $\S$ is a complete lattice under $\geq_K$, it has two extremes,
$\b v^K:={\textstyle\bigvee}^{K}_{\S}\S
={\textstyle\bigvee}^{K}\S$
and
$\u v^K:={\textstyle\bigwedge}^{K}_{\S}\S
={\textstyle\bigwedge}^{K}\S$.
By duality, $\b v^K=\u v^L$. For our purposes, we say that a function $f:\S\fto\F$ is \emph{isotone} if $v\geq_K w$ implies $f(v)\geq_K f(w)$; since the orders $\geq_I$ and $\geq_J$ are dual, this property is independent of $K$.

\section{The Main Refinement: Rematchings and Legitimate Objections}\label{sec:Sstarstar}

The definition of $\S^*$ in the introduction is based on the idea that if $v_k > a_{k\eta(k)}/2$ at a stable payoff $v$, then player $k$'s larger share must be justified via a ``binding'' outside option. The refinement $\S^*$ asks only the favored partner in each match to justify her share. It explains
why $k$ receives more than half, not why $\eta(k)$ accepts less.
  Player $\eta(k)$ can obstruct $v$ by making herself unavailable to match with $k$.
The resulting rematching triggered by $k$ exercising her outside option might well be favorable for $\eta(k)$, as illustrated by the example from Figure~\ref{810}. 
Shapley and Shubik (1971) did not pursue this possibility, but recognized its importance:
 ``the
core gives no consideration to the ability of individuals or coalitions to \emph{obstruct}
outcomes, though this is often a powerful lever in bargaining.''

A more complete cooperative theory requires understanding how objections might restructure matches,  and how that would ultimately affect the objecting player's outcome.
An objection should stand only if the objector is better off under every rematching. In the example from Figure~\ref{810}, we argued that the stable payoff given by $w=(3.5, 6.5, 4.5, 3.5)\in \S^*$ is not vulnerable to objections from player 1, who obtains less than an equal share in her efficient match. We seek to identify those stable payoffs that are not vulnerable to hypothetical objections.

\subsection{Objections to Stable Payoffs}\label{sec:rematch}

  Our approach to countering objections is conservative in the sense that we
consider rematching that substantially preserves the original payoff proposal $v$.
 Suppose player $i\in I$ objects to $v$. If $i\in U$, then no rematching is necessary and the objection is   futile.
 Suppose now that $i\in I^*$. Then, one possible response to $i$'s objection is to implement all matches other than $(i,\eta(i))$ according to the payoff divisions under $v$, and leave $i$ in the subgame with $\eta(i)$ and the players in $U$. More generally,
it might be feasible to maintain the payoffs of all $k\in N^*$ with the exception of the objecting player $i$ and one player $j\in J^*$.
Indeed, if the players of $N^*$ who keep their payoffs are matched among themselves, then
 the two sides lose equally many players: along with the objector $i\in I^*$, exactly one player $j\in J^*$ becomes unmatched.
 We require that rematching in response to $i$'s objection preserve the payoffs of all players in $N^*$ except $i$ and one $j\in J^*$. This leaves players $i$ and $j$, together with the unmatched players $U$, in a single-match assignment game $\Gamma_{ij}:=\{i,j\}\cup U$. Given our arguments for selecting $\S^*$ in single-match games, we  assume that player $i$'s objection will result in the   $\S^*$ outcome  in $\Gamma_{ij}$. 
We write $\omega_k(\Gamma_{ij})$ for player $k$'s $\S^*$ payoff in $\Gamma_{ij}$, obtained by relabeling players in \eqref{OOPf}. We call a rematching  of this kind,  together with its associated payoffs,   an \emph{$ij$-rematching} under $v$.

\begin{defn}[Rematchings and residual pairs] Suppose $v\in\S$.
  For $i\in I^*,j\in J^*$, we say that $(v', \eta')$ is an $ij$-\emph{rematching} under $v$ if
\begin{itemize}
    \item  $\eta'$ is a matching such that
    \bes \forall  k\in N^*\sm\{i,j\}: \eta'(k)\in N^*\sm\{i,j\},   v'_k=v_k \text{ and } v_k+v_{\eta'(k)}=a_{k{\eta'(k)}};\ees
    \item for players in $\Gamma_{ij}$, $v'$ and $\eta'$ coincide with the $\S^*$ payoffs and the efficient matching of $\Gamma_{ij}$, respectively.
\end{itemize} The pair $(i,j)$ is \emph{residual} at $v$ if there exists an $ij$-rematching under $v$. Let $\R(v)$ denote the set of residual pairs at $v$. \end{defn}

Given the symmetry between $i$ and $j$ in the two conditions of the definition, we also refer to an $ij$-rematching $(v', \eta')$ as a $ji$-rematching. We write $ij\in \R(v)$ and $ji\in \R(v)$ for $(i,j)\in \R(v)$, and call $i$ and $j$ \emph{residual partners} at $v$.

In words, an $ij$-rematching under $v$ is a matching $\eta'$ and a payoff profile $v'$ feasible under $\eta'$ such that
all    players matched under $\eta$ with the exception of $i$ and  $j$ are matched with one another and receive their payoffs under $v$. Furthermore, the players in the ``residual'' single-match ``subgame'' $\Gamma_{ij}$ are matched efficiently within $\Gamma_{ij}$ and receive their $\S^*$ payoffs. A residual pair is thus a pair whose payoffs can be determined in the residual game $\Gamma_{ij}$ while all other players in $N^*$ keep their payoffs under $v$.

Note that an $i\eta(i)$-rematching  $(v', \eta')$ always exists, so $i\eta(i)\in \R(v)$ for every $i\in I^*$; in this case the definition implies that $\eta'(i)=\eta(i)$ (since $\eta$ is the unique efficient matching in the assignment game, $i\eta(i)$ is the unique efficient match in the single-match game $\Gamma_{i\eta(i)}$). This rematching isolates $i$ with her efficient partner and the players in $U$. If an objector could choose the rematching, both $i$ and $\eta(i)$ could insist on it. Since $v_i+v_{\eta(i)}=a_{i\eta(i)}=\omega_i(\Gamma_{i\eta(i)})+\omega_{\eta(i)}(\Gamma_{i\eta(i)})$, the payoff $v$ could withstand both objections only by assigning to $i$ and $\eta(i)$ their $\S^*$ payoffs in $\Gamma_{i\eta(i)}$. Applied to every efficient match, this yields the ``shifted Rubinstein payoffs'' of Elliott and Nava (2019) under equal proposal probabilities. These reflect only outside options provided by players in $U$ and are in general unstable (as demonstrated by the example from the introduction). We therefore do not allow an objector to dictate the rematching. Accordingly, the next definition posits that a player $k\in N^*$ can effectively object to a proposed stable payoff $v$ only if she is better off in every $kl$-rematching under $v$.

\begin{defn}[Legitimate objections]\label{defnobj} Player $k\in N^*$ has a \emph{legitimate objection} to $v\in \S$ if
$ v_k<v'_k$  for every
 $kl$-rematching $(v', \eta')$ under $v$.  Let $\I(v)$ and $\J(v)$ denote the sets of players in $I^*$ and $J^*$, respectively,  who have a   legitimate objection to $v$.
\end{defn}

Since $k\eta(k)\in\R(v)$, the quantifier in the definition is never vacuous.\fn{Residual partners $i$ and $j$ need not be matched in an $ij$-rematching: the efficient matching of $\Gamma_{ij}$ may match one of them with a player in $U$. In that case, neither is better off in the rematching, so neither has a legitimate objection to $v$.} The sets $\mathcal{I}(v)$ and $\mathcal{J}(v)$ can be expressed in terms of residual pairs:
\beas
\I(v)&=&\{i\in I^*\mid \forall j\in J^* ,~ ij \in \R(v)  \implies v_i< \omega_i(\Gamma_{ij}) \}\\
\J(v)&=&\{j\in J^*\mid \forall i\in I^* ,~ ij \in \R(v)  \implies v_j< \omega_j(\Gamma_{ij}) \}.\eeas

We can now introduce our main cooperative solution concept.

 \begin{defn}[Main refinement]
$\S^{**}$ is the set of stable payoffs $v$ with the property that no player $k \in N^*$ has a legitimate objection to $v$:
\[\S^{**}= \{v\in \S\mid \I(v)=\J(v)=\emptyset\}.\]\end{defn}

Sets of payoffs free of objections from a given player in $N^*$, or more broadly from all players on a given side, play an important role in the analysis. Let
\beas \S^{**i}&=&\{w\in \S \mid i\notin \I(w)\}\\
\S^{**I}&=&\{w\in \S \mid  \I(w)=\emptyset\}
\eeas denote the sets of stable payoffs to which player $i\in I^*$ does not have a legitimate objection and to which no player in $I^*$ has a legitimate objection, respectively (with $\S^{**j}$ and $\S^{**J}$ defined symmetrically). Thus, $\S^{**}=\S^{**I}\cap\S^{**J}$.

Lemma \ref{lemSstarstarsub} below shows that
$\S^{**}$ is a refinement of $\S^{*}$: if a $kl$-rematching justifies a less-than-equal share for a player $k\in N^*$, then the more-than-equal share of $\eta(k)$ equals a binding outside option (as required by the definition of $\S^*$). The proof of Lemma~\ref{lemSstarstarsub} and other proofs omitted in the main body of the paper appear in the Appendix.

\begin{lem}[$\S^{**}$ is a refinement of $\S^{*}$]\label{lemSstarstarsub} $\S^{**} \subseteq \S^{*}$.
\end{lem}

Figure~\ref{S**fig3} in the introduction illustrates the four solution concepts discussed here---the set of stable payoffs, Rochford's solution and our two refinements of stability---in the assignment game from Figure~\ref{810}. Since $v_2=10-v_4$ and $v_3=8-v_1$ for every $v\in \S$, we identify each stable payoff with its projection $(v_1,v_4)$ on the plane depicted in Figure~\ref{S**fig3}. In these coordinates,
\beas
\S &=& \{(v_1,v_4) \mid v_1,v_4\geq 0,\; v_1+v_4 \in[6,7]\} \\
\S^{R} &=& \{(v_1,v_4) \mid  v_1+v_4 = 6.5,\; v_1 \in [0.5,6]\} \\
\S^{*} &=& \{(v_1,v_4) \mid  v_1+v_4 = 7,\; v_1 \in[2,4]\} \\
\S^{**} &=& \{(v_1,v_4) \mid  v_1+v_4 = 7,\; v_1 \in[3,4]\}.
  \eeas
The nucleolus and the Shapley value shown in Figure~\ref{S**fig3} are given by $(v_1,v_4)=(3.25,3.25)$ and $(v_1,v_4)=(43/12,47/12)$, respectively. The nucleolus belongs to the kernel $\S^R$, whereas the Shapley value falls outside the core $\S$.\fn{In assignment games with $U\neq\emptyset$, the Shapley value also assigns positive payoffs to unmatched players, which is hard to justify when value is created and divided within matches.}

\subsection{Rematching Chains and the Asymmetry of Objections}\label{sec:chains}

Residual pairs    admit a simple characterization in terms of  rematching chains.

\begin{defn}[Rematching chains]
A \emph{rematching chain} under $v\in\S$ is a sequence of distinct players   $(k_s)_{s=0}^{\b s}$ in $K^*$ (where $K^*\in\{I^*,J^*\}$) with $\b s \geq 0$ such that\fn{For $\b s = 0$, condition~\eqref{chaincond} is vacuous.} \be \label{chaincond}  v_{k_{s+1}}+v_{\eta(k_{s})}=a_{k_{s+1} \eta(k_{s})} \text{ for } s = 0, 1, \ldots, \b s-1.\ee\end{defn}

\begin{figure}
\centering
\begin{tikzpicture}[xscale=2, yscale=1.2,scale=.8]
    \SetUpEdge[lw = 1pt, color = orange, labelcolor = white]
    \SetGraphUnit{2.5}
    \tikzset{VertexStyle/.append style={fill}, inner sep=0}
    \SetVertexMath
    \Vertex[x=0, y=0, L={i_0=i}]{i}
    \node[above = 0.2 cm of i] {$I$};
    \Vertex[x=0, y=-1.5, L=i_1]{i0}
    \Vertex[x=0, y=-3.0, L=i_2]{i1}
    \node at (0, -4.15) {$\vdots$};
    \Vertex[x=0, y=-5.8, L={i_{\b s}}]{is}
    \Vertex[x=2, y=0, L=j_0]{j0}
    \node[above = 0.2 cm of j0] {$J$};
    \Vertex[x=2, y=-1.5, L=j_1]{j1}
    \node at (2, -4.15) {$\vdots$};
    \Vertex[x=2, y=-4.3, L={j_{\b s-1}}]{js}
    \Vertex[x=2, y=-5.8, L={j_{\b s}=j}]{j}
    \tikzset{EdgeStyle/.style={solid}}
    \Edge[lw=2pt,label=$\eta$](i)(j0)
    \Edge[lw=2pt,label=$\eta$](i0)(j1)
    \Edge[lw=2pt,label=$\eta$](is)(j)
    \Edge[color=green!70!black,label=$\eta'$](j0)(i0)
    \Edge[color=green!70!black,label=$\eta'$](j1)(i1)
    \Edge[color=green!70!black,label=$\eta'$](js)(is)
\end{tikzpicture}
\caption{Rematching chain induced by a residual pair $ij \in \mathcal{R}(v)$.}\label{figchain}
\end{figure}
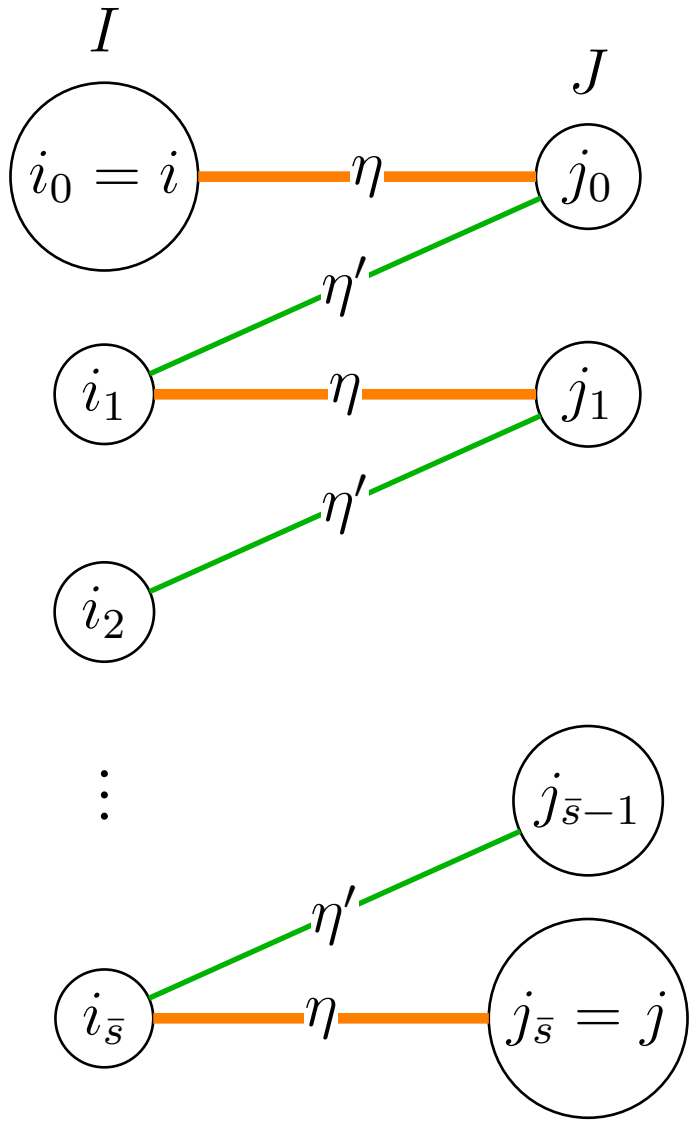

 Figure~\ref{figchain} illustrates a subset of players  involved in a rematching chain $i_0, \ldots, i_{\b s}$ corresponding to an $ij$-rematching $(v', \eta')$.
   There is a tight connection between elements of $\R(v)$ and rematching chains under $v$. We show  that
    for  $k,k'\in K^*$ with  $k\eta(k') \in \R(v)$,
every $k\eta(k')$-rematching $(v', \eta')$ under $v$ induces a rematching chain $k_0=k, \ldots, k_{\b s}=k'$ under $v$,
where  $k_{s+1} = \eta'(\eta(k_s))$ for $s = 0, 1, \ldots, \b s-1$;
conversely, the endpoints $k$ and $k'$  of any rematching chain  under $v$ generate a pair $k\eta(k')$ in $\R(v)$. 
 Lemma~\ref{lemchain} states this result for chains in $I$. \emph{For brevity, we state many of our results for one side of the market;  symmetric statements hold for the other side.} We are explicit when we invoke the symmetric version.

\begin{lem}[Residual pairs and rematching chains]\label{lemchain} Suppose that $v\in\S$, $i\in I^*$ and $j\in J^*$. The pair $ij$ belongs to $\R(v)$ if and only if there exists a rematching chain $(i_s)_{s=0}^{\b s}$   under $v$   with $i_0=i$ and $i_{\b s}=\eta(j)$. Moreover, if $ij\in\R(v)$ and $i'\in I^*$ satisfies $v_{i'}+v_j=a_{i'j}$, then $i\eta(i')\in\R(v)$. \end{lem}

Legitimate objections have an asymmetry that underlies the construction in the next section. Consider a payoff $v\in\S$, players $i\in I^*$ and $j\in J^*$, and the single-match game $\Gamma_{ij}=\{i,j\}\cup U$.
 The coalition $\Gamma_{ij}$ does not block $v$ because $v$ is in the core.
Since   $v_u=0$ for all $u\in U$ and the $\S^*$ payoffs are feasible in $\Gamma_{ij}$, it follows that
\[
v_i+v_j\geq W(\Gamma_{ij})
\geq \omega_i(\Gamma_{ij})+\omega_j(\Gamma_{ij}).
\]
Hence, any deficit of $i$ relative to her $\S^*$ payoff in $\Gamma_{ij}$ is offset by the surplus of $j$ relative to hers. 
In particular, a residual partner of an objector cannot have a legitimate objection. We have established the following result.

\begin{lem}[Asymmetry of objections]\label{lemasym}
Suppose that $v\in \S$, $i\in I^*$ and $j\in J^*$. Then, $v_j-\omega_j(\Gamma_{ij})\geq \omega_i(\Gamma_{ij})-v_i$. Hence, if $i\in\I(v)$ and $ij\in\R(v)$, then $v_j>\omega_j(\Gamma_{ij})$ and $j\notin\J(v)$.
\end{lem}

\subsection{Perturbations Along Rematching Chains}\label{sec:stablepert}

We next consider a perturbation of a stable payoff $v$ that increases the payoff of a player $i\in I^*$ by a small $\eps>0$. Feasibility requires an equal decrease in the payoff of $\eta(i)$. To preserve stability, every player in $I^*$ with a binding stability constraint with $\eta(i)$ must then gain at least $\eps$, and so on along the rematching chains under $v$ starting at $i$. By Lemma~\ref{lemchain}, each residual partner of $i$ at $v$ must therefore lose at least $\eps$. We transfer exactly $\eps$ from $j$ to $\eta(j)$ for every $j\in J^*$ such that $ij\in\R(v)$, and leave all other payoffs unchanged. These transfers reduce the slack only in the stability constraints between these residual partners and the players in $I$ with unchanged payoffs. By the same lemma, no such constraint between players in $N^*$ binds at $v$. The next result shows that the perturbed payoff is stable if, in addition, every such residual partner receives a positive payoff that exceeds the value of her match with each player in $U\cap I$.

\begin{lem}[Stable perturbations]\label{lemstable}
Suppose that $v\in\S$ and $i\in I^*$. For every $j\in J^*$ such that $ij\in\R(v)$, assume that $v_j>0$ and $v_j>a_{uj}$ for all $u\in U\cap I$. Then, for all sufficiently small $\eps>0$, the payoff profile $v^\eps$ given by
\bes
v^\eps_{i'}=\begin{cases}
v_{i'}+\eps & \text{if } i\eta(i')\in\R(v)\\
v_{i'} & \text{if } i\eta(i')\notin\R(v)
\end{cases}
\qquad\text{for all } i'\in I^*,
\ees
with the remaining payoffs determined by feasibility, is stable. In particular, $v^\eps\geq_I v$ and $v^\eps_i=v_i+\eps$.
\end{lem}

The hypothesis of Lemma~\ref{lemstable} holds whenever $i\in\I(v)$. In that case, for every $j\in J^*$ such that $ij\in\R(v)$, we have $\omega_i(\Gamma_{ij})>v_i\geq0$, and Lemma~\ref{lemasym} yields $v_j>\omega_j(\Gamma_{ij})\geq0$. If $U\cap I\neq\emptyset$, then $j$ is the only potential partner of $i$ in $\Gamma_{ij}$. Since $\omega_i(\Gamma_{ij})>0$, the match that generates maximum value in $\Gamma_{ij}$ is $(i,j)$. Then, $j$'s $\S^*$ payoff is at least the value of every alternative match $(u,j)$, and Lemma~\ref{lemasym} yields
\be\label{Ufloor}
v_j-a_{uj}\geq v_j-\omega_j(\Gamma_{ij})\geq \omega_i(\Gamma_{ij})-v_i>0 \qquad\text{for all } u\in U\cap I.
\ee
 Therefore, Lemma~\ref{lemstable} implies that $i$'s payoff can be increased while preserving stability.

\begin{cor}[Perturbations for objecting players]\label{corperturb}
Suppose that $v\in\S$ and $i\in\I(v)$. Then, for all sufficiently small $\eps>0$, the payoff profile $v^\eps$ defined in Lemma~\ref{lemstable} is stable and satisfies $v^\eps\geq_I v$ and $v^\eps_i=v_i+\eps$.
\end{cor}

Corollary~\ref{corperturb} implies that no player in $I$ has a legitimate objection to the $I$-optimal stable payoff $\b v^I$. If $i\in\I(\b v^I)$, then for $v=\b v^I$ and small $\eps>0$, the payoff $v^\eps$ is stable and $v^\eps>_I\b v^I$, contradicting $\b v^I={\textstyle\bigvee}^{I}\S$.

\begin{cor}\label{corrrr} $\b v^I\in\S^{**I}$. \end{cor}

\subsection{Marginal Contributions and Residual Pairs}\label{sec:marginal}

We now show that 
the core bounds the joint payoff of every pair $(i,j)\in I^*\times J^*$ and that the resulting bounds characterize residual pairs. Fix $v\in\S$ and such a pair. Let $\eta'$ be the union of the efficient matchings of $N^*\sm\{i,j\}$ and $\Gamma_{ij}$. Since match values are positive and both sides of $N^*\sm\{i,j\}$ have $m-1$ players, $\eta'$ matches all of these players with one another. Summing the stability constraints $v_k+v_{\eta'(k)}\geq a_{k\eta'(k)}$ over $k\in I^*\sm\{i\}$ yields
\be\label{eq:coalbound}
\sum_{k\in N^*\sm\{i,j\}} v_k\geq W(N^*\sm\{i,j\}),
\ee
with equality if and only if all these stability constraints bind. The players in $N^*$ divide $W(N)=W(N^*)$, so the left side of \eqref{eq:coalbound} is $W(N^*)-v_i-v_j$. Hence,
\be\label{eq:Cbound}
v_i+v_j\leq M_{ij}:=W(N^*)-W(N^*\sm\{i,j\}).
\ee
The constant $M_{ij}$ is \emph{independent} of $v$: it is the marginal contribution of the pair $(i,j)$ to the coalition $N^*$. Note that $M_{i\eta(i)}=a_{i\eta(i)}$, since $\eta$ induces an efficient matching among the players in ${N^*\sm\{i,\eta(i)\}}$.

When equality holds in \eqref{eq:Cbound}, it also holds in \eqref{eq:coalbound}, so all the stability constraints of the pairs in $N^*\sm\{i,j\}$ matched by $\eta'$ bind. Let $v'$ agree with $v$ on $N^*\sm\{i,j\}$ and with the $\S^*$ payoffs of $\Gamma_{ij}$ on $\Gamma_{ij}$. Then, $(v',\eta')$ is an $ij$-rematching under $v$, so $ij\in\R(v)$. Conversely, if $ij\in\R(v)$, the matching of an $ij$-rematching under $v$ matches the players in $N^*\sm\{i,j\}$ with one another at binding stability constraints. The total payoff of these players thus equals the value of a matching of their coalition, which is at most $W(N^*\sm\{i,j\})$. Hence, equality holds in \eqref{eq:coalbound}, and so in \eqref{eq:Cbound}. This proves the following result.

\begin{lem}[Stability bounds and residual pairs]\label{lemslack}
For every $v\in\S$, $i\in I^*$ and $j\in J^*$,
\bes
v_i+v_j\leq M_{ij},\qquad\text{with equality if and only if } ij\in\R(v).
\ees
\end{lem}

By
Lemma~\ref{lemslack}, a pair is residual exactly when it jointly receives its marginal contribution to the coalition $N^*$. Since $M_{ij}$ does not depend on $v$, a residual pair receives the maximum slack $v_i+v_j-a_{ij}$ that any stable payoff allows.

The result 
 further implies that a residual pair persists when the payoff of one of its members is held fixed and the other payoffs on her side weakly decrease. Suppose that $v,w\in\S$, $v\geq_I w$, $v_i=w_i$ and $ij\in\R(v)$. Then,
\[
M_{ij}=v_i+v_j\leq w_i+w_j\leq M_{ij},
\]
where the first inequality follows from $v\geq_I w$ and the second from the lemma applied to $w$. Hence, equality holds throughout, so $ij\in\R(w)$, $w_j=v_j$ and $w_{\eta(j)}=v_{\eta(j)}$.


In the next section, we present a t\^atonnement process that transforms any stable payoff into a payoff in $\S^{**}$; in particular, $\S^{**}$ is nonempty.

\section{Clearing Objections and the Lattice Structure of $\S^{**}$:\\ A Constructive Approach}\label{sec:perturbations}

Starting from a stable payoff $v\in\S$, we first clear the legitimate objections of players on one side of the market, say $I$, through calibrated reductions in the payoffs on side $J$. We show that each player-targeted adjustment preserves stability and creates no new objections on the other side. Cycling these adjustments clears all objections on side $I$ in finitely many steps. We then clear the objections of side $J$ symmetrically, without undoing the first stage.

\subsection{The Operator $F^i$}\label{sec:leastadj}

Fix $v\in\S$ and $i\in I^*$. By Lemma~\ref{lemslack}, a stable payoff that assigns $i$ at least $t_i$ assigns every $j\in J^*$ at most $M_{ij}-t_i$. Hence, every stable payoff $w\geq_I v$ with $w_i\geq t_i$ satisfies $w_j\leq\min(v_j,M_{ij}-t_i)$ for all $j\in J^*$. Given a target payoff $t_i$ for $i$, the following adjustment sets the payoff of every $j\in J^*$ at this upper bound. 
We restrict attention to $t_i\leq\b v^I_i$, since no stable payoff assigns $i$ more than $\b v^I_i$.

\begin{defn}[The operator $F^{i,t_i}$]\label{defnFidelta}
For $v\in\S$, $i\in I^*$ and $t_i\in[v_i,\b v^I_i]$, define
\bes
F_j^{i,t_i}(v)=\min(v_j,M_{ij}-t_i)\qquad\text{for all } j\in J^*,
\ees
with the remaining payoffs determined by feasibility.
\end{defn}

Since $M_{i\eta(i)}=a_{i\eta(i)}$ and $t_i\geq v_i$, we have that $F_{\eta(i)}^{i,t_i}(v)=a_{i\eta(i)}-t_i$, so $F_i^{i,t_i}(v)=t_i$. The payoff of every $j\in J^*$ decreases by $\max(t_i+v_j-M_{ij},0)$, and by feasibility, her efficient partner gains the same amount. By construction, $F^{i,t_i}(v)$ is feasible and $\geq_I$-dominates $v$, and $F^{i,v_i}(v)=v$ by Lemma~\ref{lemslack}.
The next result shows that $F^{i,t_i}(v)$ is stable, so the upper bounds $\min(v_j,M_{ij}-t_i)$ are attained simultaneously. It also characterizes $F^{i,t_i}(v)$ as the $\geq_I$-least stable payoff that $\geq_I$-dominates $v$ and assigns $i$ at least $t_i$. In this sense, the adjustment increases the payoffs on side $I$ by the least amounts that stability requires, given $i$'s target payoff $t_i$.

\begin{lem}[Stability and meet characterization of $F^{i,t_i}$]\label{lemmeet}
For $v\in\S$, $i\in I^*$ and $t_i\in[v_i,\b v^I_i]$, we have $F^{i,t_i}(v)\in\S$ and
\bes
F^{i,t_i}(v)={\textstyle\bigwedge}^{I}\{w\in\S\mid w\geq_I v,\ w_i\geq t_i\}.
\ees
\end{lem}

The proof  shows that the meet $w$ of the set in the statement coincides with $F^{i,t_i}(v)$. The set contains $\b v^I$, so $w$ is stable and belongs to the set (Section~\ref{sec:prelim}). Suppose that $w_j<v_j$ for some $j\in J^*$, and consider the perturbation of Lemma~\ref{lemstable}, with the roles of the two sides interchanged, that increases the payoff of $j$ by a small $\eps>0$. The perturbation decreases the payoffs of the residual partners of $j$ at $w$. By Lemma~\ref{lemslack}, the payoff of each of them under $w$ exceeds her payoff under $v$, so the perturbed payoff is stable and $\geq_I$-dominates $v$. Since $w$ is the meet, the perturbed payoff must assign $i$ less than $t_i$. Hence, $ij$ is residual at $w$ and $w_i=t_i$, so $w_j=M_{ij}-t_i$. The payoff of every $j\in J^*$ under $w$ is thus either $v_j$ or $M_{ij}-t_i$, and the upper bound $\min(v_j,M_{ij}-t_i)$ is attained.

As the target payoff $t_i$ varies in $[v_i,\b v^I_i]$, the payoff of
player $j\in  J^*$ under $F^{i,t_i}(v)$ remains unchanged for $t_i\leq M_{ij}-v_j$. Above this threshold, each increase in $t_i$ is matched by an equal transfer from $j$ to $\eta(j)$. Hence, $ij$ is residual at $F^{i,t_i}(v)$ exactly when $t_i\geq M_{ij}-v_j$. The adjustment thus carries out the transfers along the rematching chains starting at $i$ and extends them as new residual partners become available.

To identify the smallest payoff of $i$ needed to clear her objection, let $\theta_{ij}:=\omega_i(\Gamma_{ij})$ denote $i$'s $\S^*$ payoff in the single-match game with $j$. Clearing $i$'s objection through the pair $ij$ requires that $ij$ become residual, that is, $t_i\geq M_{ij}-v_j$, and that $t_i\geq\theta_{ij}$. Formally, if $i$ does not object to a stable payoff $w\geq_I v$, then there exists $j\in J^*$ such that $ij\in\R(w)$ and $w_i\geq\theta_{ij}$, and Lemma~\ref{lemslack} yields $w_i=M_{ij}-w_j\geq M_{ij}-v_j$. Hence, every $w\in\S^{**i}$ with $w\geq_I v$ satisfies $w_i\geq \u t_i(v)$, where
\be\label{Ficlosed}
\u t_i(v):=\min_{j\in J^*}\max(M_{ij}-v_j,\theta_{ij}).
\ee
Lemma~\ref{lemslack} implies that $\u t_i(v)\geq v_i$, with equality if and only if there exists $j\in J^*$ such that $ij\in\R(v)$ and $v_i\geq\theta_{ij}$, that is, if and only if $i\notin\I(v)$. Moreover, $\b v^I\geq_I v$ and $\b v^I\in\S^{**I}\subseteq\S^{**i}$ by Corollary~\ref{corrrr}, so $\u t_i(v)\leq\b v^I_i$. Hence, $\u t_i(v)\in[v_i,\b v^I_i]$, and the adjustment with target payoff $t_i=\u t_i(v)$ defines our player-targeted operator.

\begin{defn}[The operator $F^i$]\label{defnFi}
For $v\in\S$ and $i\in I^*$, define $F^i(v):=F^{i,\u t_i(v)}(v)$.
\end{defn}

By Definition~\ref{defnFidelta}, $F_i^i(v)=\u t_i(v)$ and
\begin{align}
F_j^i(v)&=\min(v_j,M_{ij}-\u t_i(v))\qquad\text{for all } j\in J^*,\label{FiclosedJ}\\
F_{i'}^i(v)&=\max(v_{i'},\u t_i(v)-M_{i\eta(i')}+a_{i'\eta(i')})\qquad\text{for all } i'\in I^*,\label{Ficlosed2}
\end{align}
where \eqref{Ficlosed2} holds for $i'=i$ because $M_{i\eta(i)}=a_{i\eta(i)}$ and $\u t_i(v)\geq v_i$.

The next result establishes the properties of $F^i$ on which the rest of the construction builds. By feasibility, the right-hand sides of \eqref{Ficlosed} and \eqref{Ficlosed2} are weakly increasing in the payoffs on side $I$, so $F^i$ is isotone. Parts (i) and (ii) show that $F^i$ clears $i$'s objection with the least gain for side $I$: $F^i(v)$ is the $\geq_I$-least stable payoff that $\geq_I$-dominates $v$ and to which $i$ does not object. Part (iii) shows that $F^i$ creates no objections on side $J$. Part (iv) strengthens part (iii) for players whose payoffs decrease, whether or not they object to $v$. If the payoff of $j$ decreases, then $ij$ is residual at $F^i(v)$ and $i$ receives at most $\theta_{ij}$, so by Lemma~\ref{lemasym}, $j$ receives at least her $\S^*$ payoff in $\Gamma_{ij}$. If the payoff of $j$ does not change, then every residual pair containing $j$ persists, as noted after Lemma~\ref{lemslack}, so $j$ objects only if she objects to $v$.

\begin{lem}[Properties of $F^i$]\label{thmFiprops}
For every $i\in I^*$, the function $F^i$ is isotone, and for every $v\in\S$:
\begin{enumerate}
\item[(i)] $F^i(v)\in\S$ and $F^i(v)\geq_I v$, with equality if and only if $i\notin\I(v)$;
\item[(ii)] $F^i(v)\in\S^{**i}$ and $F^i(v)={\textstyle\bigwedge}^{I}\{w\in\S^{**i}\mid w\geq_I v\}$;
\item[(iii)] $\J(F^i(v))\subseteq\J(v)$;
\item[(iv)] if $F_j^i(v)<v_j$ for $j\in J^*$, then $j\notin\J(F^i(v))$.
\end{enumerate}
\end{lem}

\subsection{Clearing the Objections of   Side $I$} \label{sec:oneside}
We compose the player-targeted operators into a single sweep $ F^I$ through $I^*$.

\begin{defn}[The operator $F^I$]\label{defntildeFI}
Fix an arbitrary ordering $(i_1,\ldots,i_{m})$ of $I^*$, and define
\bes
F^I:=F^{i_m}\circ\ldots\circ F^{i_{1}}.
\ees
\end{defn}

A single application of $F^I$ cycles over the players in $I^*$ in the fixed order $(i_1,\ldots,i_m)$, applying $F^{i_q}$ at stage $q$. Since clearing player $i_q$'s objection may create objections for players processed earlier, one sweep   need not generate a payoff in $\S^{**I}$. We therefore iterate $F^I$. By Lemma~\ref{thmFiprops}.(i), the sequence $\big((F^I)^{(z)}(v)\big)_{z\geq0}$ lies in $\S$ and is weakly increasing with respect to $\geq_I$. Since it is bounded above by $\b v^I$, it converges. We establish a stronger result: the sequence becomes constant after a number of iterations bounded uniformly over $v\in\S$.

\begin{thm}[Uniform finite termination]\label{thmfinite}
There is an integer $Z$, depending only on the assignment game, such that
\bes
(F^I)^{(z)}(v)=(F^I)^{(Z)}(v) \quad \text{ for every } v\in \S \text{ and every } z\geq Z.
\ees
\end{thm}

By \eqref{Ficlosed} and \eqref{Ficlosed2}, the payoff of every player on side $I$ after a sweep is obtained by taking minima and maxima of constants and of the payoffs on side $I$ before the sweep, shifted by constants. Near a fixed point $w$ of $F^I$, the payoff of player $i$ after a sweep is determined by an expression that takes the value $w_i$ at $w$. Its difference from $w_i$ is therefore either zero or the corresponding difference for some player on side $I$ before the sweep. These differences thus take at most $m+1$ values along the iteration. Since the payoffs on side $I$ are weakly increasing, the process terminates within $m^2$ sweeps of entering a neighborhood of $w$. The iterates from every stable payoff converge to a fixed point of $F^I$, so continuity of $F^I$ and compactness of $\S$ yield a uniform bound.

The t\^atonnement process iterating $F^I$ from any $v\in\S$ is thus an exact algorithm. It reaches a fixed point of $F^I$ in at most $Z$ sweeps and stops as soon as a sweep leaves the payoff profile unchanged. The integer $Z$ pins down the outcome of the process as the $Z$th iterate, which defines our main operator $\Phi^I$.

\begin{defn}[The operator $\Phi^I$]\label{thmcontttt}
For every $v\in \S$, define
\bes
\Phi^I(v):=(F^I)^{(Z)}(v).
\ees
\end{defn}

The operator $\Phi^J$ is defined symmetrically, repeatedly cycling through the player-targeted operators $F^j$ for $j\in J^*$.

Because the iteration defining $\Phi^I$ terminates after finitely many sweeps, the properties of the mappings $F^i$ carry over to $\Phi^I$.

\begin{cor}[Properties of $\Phi^I$]\label{lemFIclosedKccs}
The function $\Phi^I$ is isotone and continuous, and for every $v \in \S$:
\begin{enumerate}
\item[(i)] $\Phi^I(v)\in \S^{**I}$;
\item[(ii)] $\Phi^I(v) \geq_I v$, with equality if and only if $v\in \S^{**I}$;
\item[(iii)] $\J(\Phi^I(v)) \subseteq \J(v)$;
\item[(iv)] if $v\in \S^{**J}$, then $\Phi^I(v)\in \S^{**}$.
\end{enumerate}
\end{cor}

Parts (i) and (ii) of Corollary~\ref{lemFIclosedKccs} imply that $\S^{**I}$ is the set of fixed points of $\Phi^I$. Combining part (i) with the   counterpart of   (iv) for side $J$ shows that a single application of $\Phi^I$ followed by a single application of $\Phi^J$ takes any stable payoff into $\S^{**}$. The second application does not undo the first.

\begin{thm}[Existence]\label{thmcont0}
For every $v\in\S$, we have $\Phi^J(\Phi^I(v))\in\S^{**}$. In particular, $\S^{**}\neq\emptyset$.
\end{thm}

\subsection{Characterization of $\Phi^I$ and the Lattice Structure of $\S^{**}$}\label{latticestructure}
For $v\in \S$, let
\bes
\D^I(v)=\{w\in \S^{**I} \mid w\geq_I v \}.\ees
By Corollary~\ref{lemFIclosedKccs}, $\Phi^I(v)\in \D^I(v)$, so $\D^I(v)\neq \emptyset$  for every $v\in \S$.
  Moreover, every $w\in \D^I(v)$ belongs to $\S^{**I}$ and is thus a fixed point of $\Phi^I$ by Corollary~\ref{lemFIclosedKccs}.(ii). Since $w\geq_I v$ and $\Phi^I$ is isotone, $w=\Phi^I(w)\geq_I \Phi^I(v)$. These observations lead to the following characterization of $\Phi^I$, which is the side-level counterpart of the player-level characterization of $F^i(v)$ in Lemma~\ref{thmFiprops}.

\begin{thm}[Characterization of $\Phi^I$]\label{Fcharlem1} For $v\in \S$,
\bes
\Phi^I(v)={\textstyle\bigwedge}^{I}\D^I(v).
\ees
\end{thm}

Thus, $\Phi^I(v)$ is the \emph{$\geq_I$-least stable payoff that $\geq_I$-dominates $v$ and to which no player in $I$ has a legitimate objection}. This is the sense in which the t\^atonnement process that iterates $F^I$ clears the objections of players in $I$ with \emph{minimal payoff increases}.  The characterization also  implies that $\Phi^I$ is \emph{independent of the ordering} $(i_1,\ldots,i_m)$ used to define it.

We turn to the lattice structure of $\S^{**}$. Recall that for every nonempty $X\subseteq \S$, both ${\textstyle\bigwedge}^{I} X$ and ${\textstyle\bigvee}^{I} X$ belong to $\S$. The next result shows that the conclusion for ${\textstyle\bigwedge}^{I}$ extends to $\S^{**I}$.

\begin{lem}[$\S^{**I}$ is closed under ${\textstyle\bigwedge}^{I}$]\label{lemFIclosedKq}
For any nonempty $X\subseteq  \S^{**I}$, we have ${\textstyle\bigwedge}^{I} X \in \S^{**I}$.
\end{lem}

We can now establish that $(\S^{**},\ge_I)$ is a complete lattice, with meet and join recovered from the operators $\Phi^I$ and $\Phi^J$.

\begin{thm}[Lattice structure of $\S^{**}$]\label{thmlattice}
$(\S^{**},\ge_I)$ is a complete lattice, and for any nonempty  $X\subseteq \S^{**}$,
\bes
{\textstyle\bigwedge}^{I}_{\S^{**}} X=\Phi^J({\textstyle\bigwedge}^{I} X),
\qquad
{\textstyle\bigvee}^{I}_{\S^{**}} X=\Phi^I({\textstyle\bigvee}^{I} X).\ees
Furthermore, the $I$-optimal payoff  in $\S^{**}$ is $\Phi^J(\b v^I)$ and the $J$-optimal payoff  in $\S^{**}$ is $\Phi^I(\b v^J)$.
\end{thm}
 To prove the result,
 consider a nonempty set $X\subseteq \S^{**}$.
  By Lemma~\ref{lemFIclosedKq}, ${\textstyle\bigwedge}^{I} X\in \S^{**I}$, so Corollary~\ref{lemFIclosedKccs}.(iv) applied to the $J$ side yields $\Phi^J({\textstyle\bigwedge}^{I} X)\in \S^{**}$. Part (ii) of the same corollary implies that $x\geq_I {\textstyle\bigwedge}^{I} X\geq_I \Phi^J({\textstyle\bigwedge}^{I} X)$ for all $x\in X$, so $\Phi^J({\textstyle\bigwedge}^{I} X)$ is a $\geq_I$-lower bound for $X$ in $\S^{**}$. For any $\geq_I$-lower bound $w\in \S^{**}$ of $X$, we have $w\geq_J {\textstyle\bigwedge}^{I} X$ and $w\in\S^{**J}$, so $w\in \D^J({\textstyle\bigwedge}^{I} X)$. By Theorem~\ref{Fcharlem1} applied to the $J$ side, $w\geq_J \Phi^J({\textstyle\bigwedge}^{I} X)$, that is, $\Phi^J({\textstyle\bigwedge}^{I} X)\geq_I w$. Thus,  $\Phi^J({\textstyle\bigwedge}^{I} X)$ is the $\ge_I$-greatest lower bound
of $X$ in $\S^{**}$. The join formula follows symmetrically.

Finally, $\b v^I\in \S^{**I}$ by Corollary~\ref{corrrr}. Since $\S^{**}\subseteq \S^{**J}\subseteq \D^J(\b v^I)$, Corollary~\ref{lemFIclosedKccs}.(iv) and Theorem~\ref{Fcharlem1}, both applied to the $J$ side,
imply that $\Phi^J(\bar v^I)$ is the $\geq_J$-least, and hence the $\geq_I$-greatest, element of $\S^{**}$, that is, the $I$-optimal payoff in $\S^{**}$. The argument for the $J$-optimal payoff $\Phi^I(\bar v^J)$ is symmetric.
Thus, each side-optimal payoff in $(\S^{**},\ge_I)$ is reached by a one-sided process.

\subsection{Fixed-Point Characterizations of $\S^{**}$}\label{sec:Tarski}
Unlike $\S^R$ and $\S^*$, which belong to Moldovanu's
(1990, 1993) class of solutions based only on matched players'
direct outside options, $\S^{**}$ does not lend itself
to an immediate fixed-point formulation. Payoff adjustments
can activate or disrupt payoff-preserving rematching chains,
changing the single-match games relevant to a player's
objection and creating a moving target for clearing it.
Our construction overcomes this difficulty: both
  compositions $\Phi^J\circ\Phi^I$ and $F^J\circ F^I$   yield fixed-point characterizations of $\S^{**}$.

\begin{thm}[Fixed-point characterizations]\label{thmcont}
$\S^{**}$ is the set of fixed points of $\Phi^J\circ \Phi^I$. It is also the set of fixed points of $F^J\circ F^I$.
\end{thm}

To prove the first statement, note that if $v$ is a fixed point of $\Phi^J\circ \Phi^I$, then Theorem~\ref{thmcont0} yields $v=\Phi^J(\Phi^I(v))\in \S^{**}$. Conversely, $\Phi^J(v)=\Phi^I(v)=v$ for  every $v\in \S^{**}$ by Corollary~\ref{lemFIclosedKccs}.(ii) applied to both sides. Hence, $\Phi^J\circ \Phi^I$  projects $\S$ onto $\S^{**}$.

The second statement requires a separate argument
because $F^J\circ F^I$ need not map $\S$ into
$\S^{**}$. The Appendix establishes directly that
no player has a legitimate objection to a fixed
point of this composition.

Either fixed-point characterization offers an alternative route to the lattice structure of $\S^{**}$ via Tarski's (1955) fixed-point theorem, which establishes that the fixed points of an isotone self-map of a complete lattice form a complete lattice. The player-targeted operators are isotone by Lemma~\ref{thmFiprops} and its symmetric version, so the compositions $F^J\circ F^I$ and $\Phi^J\circ\Phi^I$ are isotone self-maps of the complete lattice $(\S,\ge_I)$. The route via $F^J\circ F^I$ establishes the nonemptiness and lattice structure of $\S^{**}$ without relying on finite termination of the t\^atonnement process.

The constructive approach to Theorem~\ref{thmlattice} has several
advantages over the  high-level routes provided by Tarski's theorem. First, $\Phi^J\circ\Phi^I$ maps every stable payoff into $\S^{**}$, so existence follows directly, and by Theorem~\ref{thmfinite} the process defining $\Phi^I$ and $\Phi^J$ yields an exact algorithm that reaches $\S^{**}$ from any stable payoff in finitely many steps. Second, the operators $\Phi^I$ and $\Phi^J$ provide explicit formulae
for the meet and join in $(\S^{**},\ge_I)$ and identify its lattice extremes. Third, each operator clears its side's objections through minimal payoff increases, independently of the ordering of
player-targeted operators.

\section{Other Structural Properties of $\S^{**}$}\label{sec:structure}

In this section, we further examine the structure of the refined solution. We show that $\S^{*}$ and $\S^{**}$ need not be sublattices of the ambient lattice $(\S,\ge_I)$, nor convex subsets of $\Real^N$. We also provide a geometric description of $\S^{**}$.

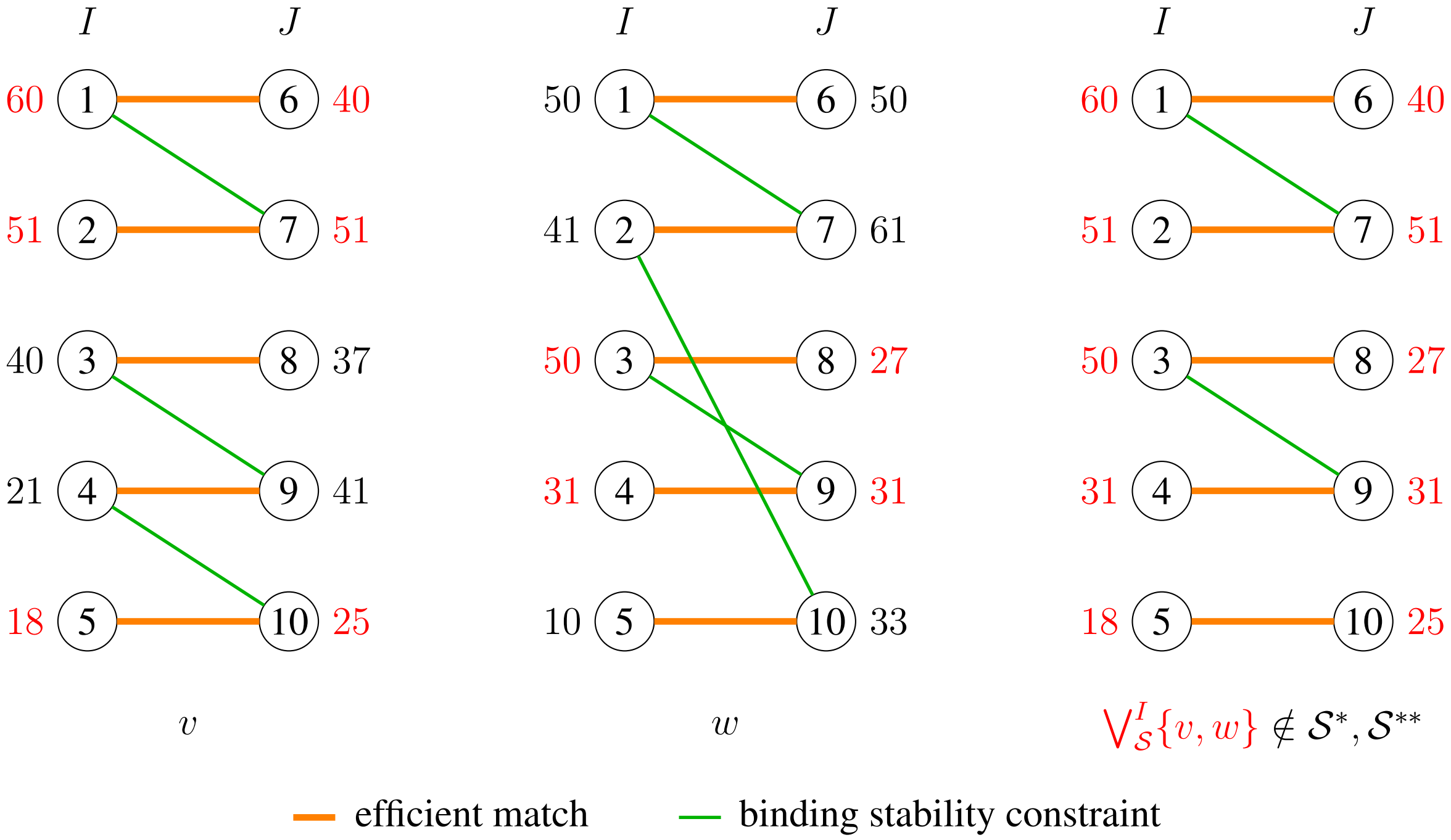
\begin{figure}[t]
\centering
\begin{tikzpicture}[xscale=1.2, yscale=1.4]

\tikzset{
  VertexStyle/.style = {
    shape = circle,
    draw,
    fill = white,
    minimum size = 18pt,
    inner sep = 0pt,
    font = \normalsize
  }
}

\Vertex[x=0, y=4, L=1]{vI2} \node[left=9pt] at (vI2) {$\textcolor{red}{60}$};
\Vertex[x=0, y=3, L=2]{vI1} \node[left=9pt] at (vI1) {$\textcolor{red}{51}$};
\Vertex[x=0, y=2, L=3]{vI3} \node[left=9pt] at (vI3) {$40$};
\Vertex[x=0, y=1, L=4]{vI4} \node[left=9pt] at (vI4) {$21$};
\Vertex[x=0, y=0, L=5]{vI5} \node[left=9pt] at (vI5) {$\textcolor{red}{18}$};

\Vertex[x=1.8, y=4, L=6]{vJ2} \node[right=9pt] at (vJ2) {$\textcolor{red}{40}$};
\Vertex[x=1.8, y=3, L=7]{vJ1} \node[right=9pt] at (vJ1) {$\textcolor{red}{51}$};
\Vertex[x=1.8, y=2, L=8]{vJ3} \node[right=9pt] at (vJ3) {$37$};
\Vertex[x=1.8, y=1, L=9]{vJ4} \node[right=9pt] at (vJ4) {$41$};
\Vertex[x=1.8, y=0, L=10]{vJ5} \node[right=9pt] at (vJ5) {$\textcolor{red}{25}$};

\draw[orange, line width=2pt] (vI1)--(vJ1);
\draw[orange, line width=2pt] (vI2)--(vJ2);
\draw[orange, line width=2pt] (vI3)--(vJ3);
\draw[orange, line width=2pt] (vI4)--(vJ4);
\draw[orange, line width=2pt] (vI5)--(vJ5);
\draw[green!70!black, line width=1pt] (vJ1)--(vI2);
\draw[green!70!black, line width=1pt] (vI3)--(vJ4);
\draw[green!70!black, line width=1pt] (vI4)--(vJ5);

\node at (0,4.6) {$I$};
\node at (1.8,4.6) {$J$};
\node at (0.9,-0.8) {$v$};

\Vertex[x=4.8, y=4, L=1]{vpI2} \node[left=9pt] at (vpI2) {$50$};
\Vertex[x=4.8, y=3, L=2]{vpI1} \node[left=9pt] at (vpI1) {$41$};
\Vertex[x=4.8, y=2, L=3]{vpI3} \node[left=9pt] at (vpI3) {$\textcolor{red}{50}$};
\Vertex[x=4.8, y=1, L=4]{vpI4} \node[left=9pt] at (vpI4) {$\textcolor{red}{31}$};
\Vertex[x=4.8, y=0, L=5]{vpI5} \node[left=9pt] at (vpI5) {$10$};

\Vertex[x=6.6, y=4, L=6]{vpJ2} \node[right=9pt] at (vpJ2) {$50$};
\Vertex[x=6.6, y=3, L=7]{vpJ1} \node[right=9pt] at (vpJ1) {$61$};
\Vertex[x=6.6, y=2, L=8]{vpJ3} \node[right=9pt] at (vpJ3) {$\textcolor{red}{27}$};
\Vertex[x=6.6, y=1, L=9]{vpJ4} \node[right=9pt] at (vpJ4) {$\textcolor{red}{31}$};
\Vertex[x=6.6, y=0, L=10]{vpJ5} \node[right=9pt] at (vpJ5) {$33$};

\draw[orange, line width=2pt] (vpI1)--(vpJ1);
\draw[orange, line width=2pt] (vpI2)--(vpJ2);
\draw[orange, line width=2pt] (vpI3)--(vpJ3);
\draw[orange, line width=2pt] (vpI4)--(vpJ4);
\draw[orange, line width=2pt] (vpI5)--(vpJ5);
\draw[green!70!black, line width=1pt] (vpI2)--(vpJ1);
\draw[green!70!black, line width=1pt] (vpI1)--(vpJ5);
\draw[green!70!black, line width=1pt] (vpI3)--(vpJ4);

\node at (4.8,4.6) {$I$};
\node at (6.6,4.6) {$J$};
\node at (5.7,-0.8) {$w$};

\Vertex[x=9.6, y=4, L=1]{vbI2} \node[left=9pt] at (vbI2) {$\textcolor{red}{60}$};
\Vertex[x=9.6, y=3, L=2]{vbI1} \node[left=9pt] at (vbI1) {$\textcolor{red}{51}$};
\Vertex[x=9.6, y=2, L=3]{vbI3} \node[left=9pt] at (vbI3) {$\textcolor{red}{50}$};
\Vertex[x=9.6, y=1, L=4]{vbI4} \node[left=9pt] at (vbI4) {$\textcolor{red}{31}$};
\Vertex[x=9.6, y=0, L=5]{vbI5} \node[left=9pt] at (vbI5) {$\textcolor{red}{18}$};

\Vertex[x=11.4, y=4, L=6]{vbJ2} \node[right=9pt] at (vbJ2) {$\textcolor{red}{40}$};
\Vertex[x=11.4, y=3, L=7]{vbJ1} \node[right=9pt] at (vbJ1) {$\textcolor{red}{51}$};
\Vertex[x=11.4, y=2, L=8]{vbJ3} \node[right=9pt] at (vbJ3) {$\textcolor{red}{27}$};
\Vertex[x=11.4, y=1, L=9]{vbJ4} \node[right=9pt] at (vbJ4) {$\textcolor{red}{31}$};
\Vertex[x=11.4, y=0, L=10]{vbJ5} \node[right=9pt] at (vbJ5) {$\textcolor{red}{25}$};

\draw[orange, line width=2pt] (vbI1)--(vbJ1);
\draw[orange, line width=2pt] (vbI2)--(vbJ2);
\draw[orange, line width=2pt] (vbI3)--(vbJ3);
\draw[orange, line width=2pt] (vbI4)--(vbJ4);
\draw[orange, line width=2pt] (vbI5)--(vbJ5);
\draw[green!70!black, line width=1pt] (vbJ1)--(vbI2);
\draw[green!70!black, line width=1pt] (vbI3)--(vbJ4);

\node at (9.6,4.6) {$I$};
\node at (11.4,4.6) {$J$};
\node at (10.5,-0.8) {$\textcolor{red}{{\textstyle\bigvee}^{I}_{\S}\{v,w\}} \notin \S^{*}, \S^{**}$};

\node at (5.7,-1.5) {
  \tikz[baseline=-0.5ex]{\draw[orange, line width=2pt] (0,0)--(0.45,0);}\, efficient match
  \qquad
  \tikz[baseline=-0.5ex]{\draw[green!70!black, line width=1pt] (0,0)--(0.45,0);}\, binding stability constraint};

\end{tikzpicture}
\caption{$\S^{*}$ and $\S^{**}$ are not sublattices of $\S$: $v,w\in\S^{**}$, while
${\textstyle\bigvee}^{I}_{\S}\{v,w\}\notin\S^{*}$.}
\label{fig:sublattice}
\end{figure}

\subsection{Failure of the Sublattice Property and of Convexity of $\S^{**}$}
As reviewed in Section~\ref{sec:prelim}, $(\S,\ge_I)$ is a complete lattice whose join ${\textstyle\bigvee}^{I}_{\S}$ and meet ${\textstyle\bigwedge}^{I}_{\S}$ coincide with the componentwise operators ${\textstyle\bigvee}^{I}$ and ${\textstyle\bigwedge}^{I}$ on the set of feasible payoffs $\F$. 
Although $(\S^{**},\ge_{I})$ is itself a
complete lattice, it need not be a sublattice of $(\S,\ge_{I})$, and neither
need $(\S^{*},\ge_{I})$: the join ${\textstyle\bigvee}^{I}_{\S}\{v,w\}$ of a pair of payoffs  $v,w\in \S^{**}$ evaluated in $\S$ can fall
outside $\S^{*}$, and hence outside $\S^{**}$.
Figure~\ref{fig:sublattice} exhibits such a pair in a $5\times5$ assignment game with
efficient matching $\eta(i)=i+5$ ($I=\{1,\dots,5\}$, $J=\{6,\dots,10\}$), and two stable payoffs $v$ and $w$ represented next to the corresponding nodes in the first and second panels, respectively. A link
between two players indicates a binding constraint: horizontal links represent efficient matches, and diagonal links
represent binding stability constraints under the corresponding stable payoff profile.
Thus, for any link $ij$ shown in the $v$ panel we have $a_{ij}=v_{i}+v_{j}$, whereas for any link $ij$ shown in the $w$ panel we have $a_{ij}=w_{i}+w_{j}$. 
 
  For every pair $(i,j)$ linked in neither panel, choose $a_{ij}<20$. Since every player receives at least $10$ under both $v$ and $w$, the stability constraints for these pairs are slack. Moreover, as $U=\emptyset$, the $\S^*$ payoff in the single-match game $\Gamma_{ij}$ is the equal split $a_{ij}/2<10$, which lies below each partner's payoff under $v$ and $w$.\fn{Such values can be chosen so that every coalition has a unique efficient matching.} 
 Every player who receives less than half of her efficient match value under $v$ or $w$ has a residual pair of this kind. Hence, both $v$ and $w$ belong to $\S^{**}$, but their join
${\textstyle\bigvee}^{I}_{\S}\{v,w\}$ does not belong to $\S^{*}$: player $10$ still receives more
than  $a_{5,10}/2$ under the join, yet---unlike under $v$ and $w$---she has no binding  outside
option. Taking the componentwise maximum on side $I$ introduces
slack in the stability constraints for both pairs $(4,10)$ and $(2,10)$, which support player $10$'s more-than-equal share in
her match with player $5$ under $v$ and $w$, respectively. Player 10's  more-than-equal share under the join is thus unjustified, so ${\textstyle\bigvee}^{I}_{\S}\{v,w\}\notin\S^{*}$.
The same example with the roles of $I$ and $J$ interchanged shows that $\S^{*}$ and $\S^{**}$ need not be closed under ${\textstyle\bigwedge}_{\S}^{I}$ either.

The example in Figure~\ref{fig:sublattice} also shows that, unlike the convex polytope $\S$,  neither $\S^{*}$ nor $\S^{**}$ need be convex: the average $(v+w)/2$ of these two payoffs   lies outside $\S^{*}$. 
Like the join, the average makes the two supporting stability constraints slack, which again leaves player 10 without a binding outside option.

\subsection{Geometric Structure of $\S^{**}$}

By Definition~\ref{defnobj} and Lemma~\ref{lemslack}, a player $i\in I^*$ has no legitimate objection to $v\in\S$ if and only if $v_i\geq\theta_{ij}$ and $v_i+v_j=M_{ij}$ for some $j\in J^*$. Hence,
\[
\S^{**I}=\bigcap_{i\in I^*}\ \bigcup_{j\in J^*}\{v\in\S\mid v_i+v_j=M_{ij},\ v_i\geq\theta_{ij}\},
\]
with the symmetric expression for $\S^{**J}$. Each set in the union is the intersection of the polytope $\S$ with a hyperplane and a closed half-space,  and is therefore a closed convex polytope. 
Distributing the intersection over the unions expresses $\S^{**I}$ and $\S^{**J}$, and consequently $\S^{**}=\S^{**I}\cap\S^{**J}$, as finite unions of closed convex polytopes. In particular, $\S^{**}$ is compact. 

\section{Implementation}\label{sec:implementation}

We seek support for $\S^{**}$ from the Nash (1953) Program: does our cooperative solution conform with non-cooperative equilibria (possibly refined as in Nash's demand game) of some sensible mechanism? If so, we have more confidence in the cooperative solution, and conversely, the non-cooperative game is legitimized by the agreement.

We propose a mechanism consisting of a demand phase potentially followed by a bargaining phase. Players participate in demand rounds $t=0,1,\ldots$ until either they reach a single-match game or no more matches are possible. If a single-match game is reached at the end of round $t$, then the remaining players bargain in rounds $t'\geq t+1$.\fn{It is convenient for our definitions to assume that a demand round takes place at $t=0$ even if $N$ is a single-match game. The limit-payoff characterization would be unchanged if such games proceeded directly to bargaining, with the no-delay refinement applied only to games that begin with a demand phase.} There is a discount factor $\d<1$ between any consecutive rounds: payoffs realized in round $t$ are discounted by $\d^t$. The transition to bargaining entails an additional friction, which we model as a (one-time) discount factor $\beta<1$ applied to the payoffs of players who proceed to the bargaining phase. For instance, this could reflect a cost of decentralized agreements relative to the centralized matching in the demand phase. Players bargain according to one of the many protocols known to generate a unique MPE outcome that converges to the $\S^*$ payoffs as $\d\fto 1$.

The demand phase is a multilateral version of the Nash (1953) demand game in the spirit of Kamecke (1989) and P\'erez-Castrillo and Sotomayor (2002). In those mechanisms, each player submits a single demand, and pairs with compatible demands are matched according to carefully designed protocols. Since the matching procedure accounts for outside options, stability emerges as a natural prediction. Equilibrium payoffs thus trace out all of $\S$. Variations select the side-optimal payoffs of the core: for instance, the $I$-optimal payoff is achieved by granting players in $I$ a first-mover advantage.

Nash-style demand games are notorious for their multiplicity of equilibria (for instance, all divisions in a trivial two-player assignment game). What distinguishes our mechanism, and what sharpens the prediction from $\S$ to $\S^{**}$, is the bargaining endgame. When the submitted demands lead to a single-match subgame, the remaining players bargain, and the outcome conforms with $\S^*$ in the limit as players become patient. A player who contemplates a more aggressive demand must then weigh the prospect of reaching such a subgame, where she obtains, in the limit, her $\S^*$ payoff---equal split when no outside option binds, and the division induced by a binding outside option otherwise. The bargaining phase is critical in implementing the principle of equity subject to no objections on which $\S^{**}$ is based.

In every demand round in which the set of remaining players is $N'$, each player $k\in N'$ submits a demand $v_k\geq 0$. The gap between $i\in I\cap N'$ and $j\in J\cap N'$ is defined as $a_{ij}-v_i-v_j$. Matching in the round proceeds in steps. First, if the maximum gap is nonnegative, a matching that maximizes the number of pairs attaining the maximum  gap is implemented. 
When several such matchings exist, priority goes to players who are efficiently matched in the remaining subgame. 
This step is then repeated within the round for the players still unmatched, as long as their maximum gap is nonnegative.

More precisely, let $N^t\subseteq N$ denote the set of remaining players at the beginning of round $t$, with $N^0=N$. If $t\geq 1$ and $N^t$ is a single-match game, then players bargain in round $t$ according to the chosen bargaining protocol. Otherwise, players engage in a demand game in round $t$, in which each $k\in N^t$ simultaneously submits a demand $v^t_k\geq 0$. Matching in round $t$ proceeds in a sequence of steps determined by the submitted demands. Set $N^t_0=N^t$, and for each \emph{step} $r\geq 0$, if $N^t_r$ contains only players on one side of the market, then all matches under $\mu^t_0,\ldots,\mu^t_{r-1}$ (this set is empty if $r=0$) are implemented in round $t$, with payoffs as specified below, and the game ends. Otherwise, recursively compute the maximum gap $g^t_r$ among pairs of players in $N^t_r$ given their demands:
\bes
g^t_r=\max_{(i,j)\in (I\cap N^t_r)\times (J\cap N^t_r)} (a_{ij}-v^t_i-v^t_j).
\ees
If $g^t_r\geq 0$, let $\mu^t_r$ be a maximum-cardinality matching among the pairs in $N^t_r$ with gap $g^t_r$, chosen, if several exist, to \emph{match the most players who are efficiently matched in the assignment game restricted to $N^t_r$}.
 Let $N^t_{r+1}$ denote the set of players in $N^t_r$ not matched under $\mu^t_r$. We then proceed to step $r+1$ in round $t$ following the same procedure. If $g^t_r<0$, then all matches under $\mu^t_0,\ldots,\mu^t_{r-1}$ (this set is empty if $r=0$) are implemented in round $t$, and the corresponding players exit the game, with each player $k$ matched under $\mu^t_{r'}$ receiving a payoff of $v^t_k+g^t_{r'}/2$, for $r'=0,\ldots,r-1$. 
 The game proceeds to round $t+1$ with the remaining set of players $N^{t+1}=N^t_r$. 
 
 The matching procedure depends only on the match values and the submitted demands, so it can be implemented in every subgame for any profile of demands.
 To make the selection among matchings consistent with these rules part of the equilibrium, in the spirit of Simon and Zame (1990), we add to the game a \emph{market maker} who implements matches and obtains payoff 1 for following the rules above and 0 otherwise.
   In the first step of the first demand round, the market maker breaks ties   in favor of the players in $N^*$. At later steps and in later rounds, the set of efficiently matched players  prioritized by  the matching procedure  is well defined because the remaining players have a unique efficient matching, and it need not consist of players in $N^*$.  
 

For this non-cooperative game, we consider subgame perfect equilibria and impose the following refinements:
\begin{enumerate}
\item[(1)] \emph{Pure strategies in the demand phase}: all players (including the market maker) use pure strategies in this phase.
\item[(2)] \emph{No delay}: all matches happen in the first demand round, and no further match is possible   (that is, all remaining players, if any, are on the same side of the market).
\item[(3)] \emph{Markov bargaining}: players use Markov strategies in the bargaining phase.
\end{enumerate}

When a single-match subgame $\Gamma$ is reached, play proceeds according to some MPE of $\Gamma$. For every discount factor $\d$, all MPEs of $\Gamma$ are payoff equivalent, so each player $k\in \Gamma$ expects the same payoff $\omega^{\d}_k(\Gamma)$ regardless of the history of play in the demand phase.

The first result of this section establishes one direction of the Nash Program correspondence: refined equilibria of the demand-and-bargaining game select payoffs in $\S^{**}$ as frictions vanish.

\begin{thm}[Equilibrium limits are in $\S^{**}$]\label{mainnon}
For any sequence $(\d,\beta)\fto(1,1)$ and any associated sequence of subgame perfect equilibria satisfying the three refinements, every limit point of the sequence of equilibrium payoffs belongs to $\S^{**}$.
\end{thm}

The proof relies on the following two lemmas.

\begin{lem}[No money left on the table in demand rounds]\label{lemgp}
In every subgame perfect equilibrium with pure-strategy demands, there cannot be a positive gap in any demand round.
\end{lem}

\begin{lem}[No delay implies stability]\label{lemgp'}
Every subgame perfect equilibrium with pure-strategy demands that satisfies the no-delay refinement implements the efficient matching $\eta$ and yields a stable payoff profile.
\end{lem}

Lemmas~\ref{lemgp} and \ref{lemgp'} reduce the proof of Theorem~\ref{mainnon} to showing that limit payoffs admit no legitimate objections. The argument is as follows. Suppose player $i\in I^*$ increases her demand above the equilibrium level. 
Player $i$ is then left unmatched in the first round, while the market maker, breaking ties in favor of players in $N^*$, rematches the remaining players along a rematching chain from $i$ to $\eta(j)$ for some $j\in J^*$. Either $i$ and $j$ proceed to bargain, together with the players in $U$, in the single-match game $\Gamma_{ij}$, or $j$ matches with a player $u\in U$ and $i$ is left without any potential partner. The binding constraints along the chain imply that $ij$ is a residual pair at the limit payoff $\hat v$. 
In the first case, the deviation is unprofitable only if $i$'s payoff is at least her bargaining payoff in $\Gamma_{ij}$, discounted by $\beta$ and $\delta$.
 This payoff converges to $\omega_i(\Gamma_{ij})$ as $(\delta,\beta)\to(1,1)$, so $\hat v_i\geq\omega_i(\Gamma_{ij})$. In the second case, the match between $j$ and $u$ implies $\hat v_j\leq a_{uj}$. If $\hat v_i$ fell short of $\omega_i(\Gamma_{ij})$, then \eqref{Ufloor} would yield $\hat v_j>a_{uj}$, a contradiction. Hence, $\hat v_i\geq\omega_i(\Gamma_{ij})$ in this case as well. In both cases, there is a residual pair $ij\in\R(\hat v)$ with $\hat v_i\geq\omega_i(\Gamma_{ij})$, which means that $i$'s objection to $\hat v$ is not legitimate.

We next establish a converse of Theorem~\ref{mainnon}: for any $\beta<1$, every $v\in\S^{**}$ assigning positive payoffs to players in $N^*$ can be implemented in a refined equilibrium of our non-cooperative game when $\d$ is sufficiently close to 1. The hypothesis that $v_k>0$ for every player $k\in N^*$ sustains the demand profile $v$ against upward deviations. When a player $k\in N^*$ deviates to a larger demand, the maximum-cardinality requirement and the tie-breaking in favor of players in $N^*$ allow two outcomes. Either a player on the opposite side is matched with some $u\in U$, leaving $k$ without any potential partner, or the remaining players are rematched according to a $kl$-rematching under $v$ for some player $l$ on the opposite side. 
In the latter case, the market maker selects $l$ with $v_k\geq\omega_k(\Gamma_{kl})$ in the equilibrium we construct, as the rules permit.
 Such an $l$ exists because $k$ has no legitimate objection to $v\in\S^{**}$. The deviation then yields $k$ zero in the first case and at most $\beta\d\omega^\d_k(\Gamma_{kl})$ in the second. Since $\omega^\d_k(\Gamma_{kl})\fto\omega_k(\Gamma_{kl})$ as $\d\fto1$ and $\omega_k(\Gamma_{kl})\leq v_k$, with $v_k>0$ and $\beta<1$, the deviation is not profitable for $\d$ above some threshold. If we had $v_k=0$, the potentially positive bargaining payoff $\omega^\d_k(\Gamma_{kl})$ for $\d<1$ would make the deviation profitable, and the construction would break down.

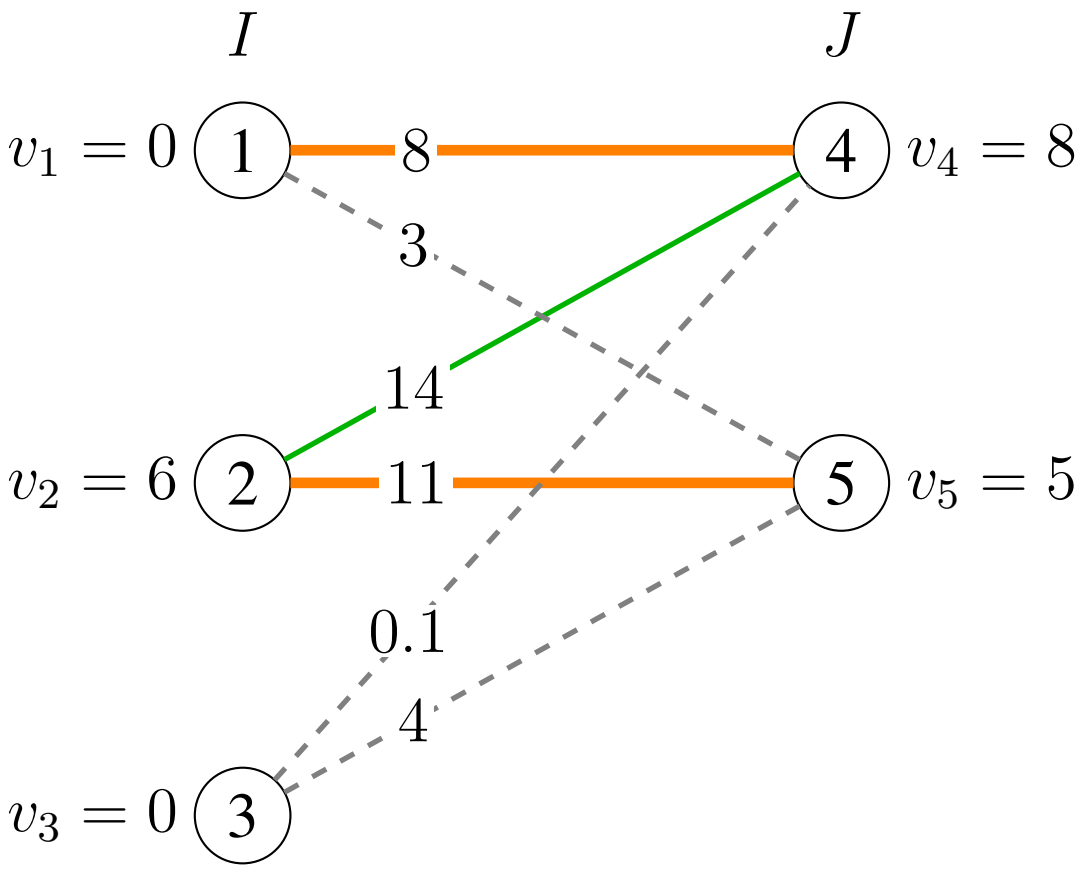
\begin{figure}[t]
\centering
\begin{tikzpicture}[xscale=2.2, yscale=1.1]
\SetUpEdge[lw = 1pt, color = orange, labelcolor = white, labelstyle = {inner sep = 1pt}]
\tikzset{
  VertexStyle/.style = {
    shape = circle,
    draw,
    fill = white,
    minimum size = 18pt,
    inner sep = 0pt,
    font = \normalsize
  }
}
\Vertex[x=0, y=4, L=1]{n1} \node[left=8pt] at (n1) {$v_1=0$};
\Vertex[x=0, y=2, L=2]{n2} \node[left=8pt] at (n2) {$v_2=6$};
\Vertex[x=0, y=0, L=3]{n3} \node[left=8pt] at (n3) {$v_3=0$};
\Vertex[x=1.8, y=4, L=4]{n4} \node[right=8pt] at (n4) {$v_4=8$};
\Vertex[x=1.8, y=2, L=5]{n5} \node[right=8pt] at (n5) {$v_5=5$};
\node at (0,4.7) {$I$};
\node at (1.8,4.7) {$J$};
\Edge[lw=2pt, style={pos=0.25}, label=$8$](n1)(n4)
\Edge[lw=2pt, style={pos=0.25}, label=$11$](n2)(n5)
\Edge[color=green!70!black, style={pos=0.25}, label=$14$](n2)(n4)
\tikzset{EdgeStyle/.style={dashed}}
\Edge[color=gray, style={pos=0.25}, label=$3$](n1)(n5)
\Edge[color=gray, style={pos=0.25}, label=$0.1$](n3)(n4)
\Edge[color=gray, style={pos=0.25}, label=$4$](n3)(n5)
\end{tikzpicture}
\caption{An assignment game with $v\in \S^{**}$ in which $v_1=0$ and $1\notin U$.}\label{fig:zeroexample}
\end{figure}

The positivity hypothesis is not redundant---a player matched under the efficient matching $\eta$ may nonetheless get zero at some payoff profiles in $\S^{**}$, as the example from Figure~\ref{fig:zeroexample} illustrates. The next lemma delineates the scope of the hypothesis.

\begin{lem}[Positive solutions]\label{lem:positive} The elements of $\S^{**}$ that assign positive payoffs to all players in $N^*$ form a nonempty dense subset of $\S^{**}$. 
Furthermore, if $U=\emptyset$, or 
every player in $U$ is a less valuable partner than every   player  in $N^*$ on the same side of the market as $U$, 
   then every 
element of 
$\S^{**}$ assigns positive payoffs to all players in $N^*$.
\end{lem}

The lemma shows that the next theorem is never vacuous, and that every payoff in $\S^{**}$ can be approximated arbitrarily closely by payoffs to which the theorem applies.

\begin{thm}[Implementation of $\S^{**}$]\label{thmconverse} Fix $v \in \mathcal{S}^{**}$ with $v_k>0$ for all $k\in N^*$. For any $\beta<1$, 
there exists $\ud<1$ such that for all $\d>\ud$, the game with frictions $(\d,\beta)$ 
admits a
subgame perfect equilibrium satisfying the three refinements 
  in which the efficient matching $\eta$ forms
 in the first demand round and players obtain payoffs $v$. 
\end{thm}

Together with Lemma~\ref{lem:positive}, Theorem~\ref{thmconverse} implies that every payoff in $\S^{**}$ is a limit of payoffs of such equilibria as $(\d,\beta)\fto(1,1)$. Therefore, by Theorem~\ref{mainnon}, $\S^{**}$ is the set of limit payoffs of subgame perfect equilibria satisfying the three refinements.

\section{Conclusion}\label{sec:conclusion}

We have proposed a refinement of the core of the assignment game of Shapley and Shubik (1971). The refinement is motivated from both cooperative and non-cooperative perspectives, in keeping with the precepts of the Nash (1953) Program.

In single-match assignment games, the refinement $\S^*$ imposes equal division to the maximum extent permitted by stability.
  This outcome is uniquely supported, in the limit as frictions vanish, by a wide range of standard non-cooperative bargaining protocols. Beyond single-match games, our cooperative theory is based on the notion of a legitimate objection. To assess a player's objection to a stable payoff, we consider all hypothetical rematchings that preserve the payoffs of the efficiently matched players, with the exception of the objector and one player on the opposite side. The two remaining players, together with the players originally unmatched, constitute a residual single-match game with payoffs given by $\S^*$. The objection is legitimate if the objector obtains a   higher payoff under every such rematching. Our main refinement $\S^{**}$ consists of the stable payoffs to which no player has a legitimate objection.

We construct a t\^atonnement process that clears the objections of players on one side of the market in finitely many steps, with the smallest stability-preserving increase in that side's payoffs. No step creates new legitimate objections on the opposite side.  The processes for the two sides define operators $\Phi^I$ and $\Phi^J$ on $\S$, and applying them in succession leaves no player with a legitimate objection. The solution $\S^{**}$ is nonempty, equals the set of fixed points of $\Phi^J\circ \Phi^I$, and forms a complete lattice. Its meet, join and lattice extremes are given by explicit formulae in terms of $\Phi^I$ and $\Phi^J$.

Our non-cooperative implementation employs a hybrid mechanism that combines a multilateral Nash-style demand game, potentially extending over several rounds, with an infinite-horizon bargaining game  played 
if a single-match subgame is reached at the end of a demand round. 
  The prospect of bargaining in such a subgame is the non-cooperative counterpart of our cooperative notion of legitimate objections.   The set of limit payoffs of refined subgame perfect equilibria  is exactly $\S^{**}$.

Shapley and Shubik drew attention to the core's neglect of the ability of players to \emph{obstruct} outcomes, suggesting that stability alone might not provide a fully satisfactory solution. Disciplined by
 the Nash Program,
our refinement addresses this concern by excluding stable payoffs that admit legitimate objections.

\section*{Appendix}

\begin{proof}[Proof of Lemma~\ref{lemSstarstarsub}]
Toward a contradiction, consider a payoff profile $v$ in $\S^{**}\sm \S^*$. For such a $v$, there exists an efficient match $(i,j)$ such that either $v_j>a_{ij}/2$ and
\be\label{noalt}
v_{i'}+v_j>a_{i'j}, \quad \forall i'\in I\sm \{i\}
\ee
or the symmetric conditions hold with the roles of the two market sides interchanged. Without loss of generality, assume we are in the former case. It follows from \eqref{noalt} and Lemma~\ref{lemchain} that $ij$ is the only residual pair at $v$ that contains $i$. As $v\in \S^{**}$, this yields $v_i\geq \omega_i(\Gamma_{ij})$.

Since $j=\eta(i)$, all matches in $\Gamma_{ij}$ create value at most $a_{ij}$, so $\omega_i(\Gamma_{ij})+\omega_j(\Gamma_{ij})=a_{ij}=v_i+v_j$. Together with $v_i\geq\omega_i(\Gamma_{ij})$, this yields $v_j\leq\omega_j(\Gamma_{ij})$. Therefore, $a_{ij}/2<v_j\leq\omega_j(\Gamma_{ij})$.

The inequality $a_{ij}/2<\omega_j(\Gamma_{ij})$ is possible only if $U\subset I$ and $\omega_j(\Gamma_{ij})=a_{uj}$ for some $u\in U$. 
Stability implies $v_u=0$ and $v_j\geq a_{uj}=\omega_j(\Gamma_{ij})\geq v_j$, so $v_j+v_u=a_{uj}$, contradicting \eqref{noalt}.
\end{proof}

\begin{proof}[Proof of Lemma~\ref{lemchain}]
To prove the ``only if'' part, suppose that $ij\in \R(v)$. Let $(v',\eta')$ be an $ij$-rematching under $v$. Set $i_0=i$, $j_0=\eta(i_0)$, and as long as $j_s\neq j$, define recursively
\bes
i_{s+1}=\eta'(j_s) \text{ and } j_{s+1}=\eta(i_{s+1}) \text{ for } s\geq 0.
\ees
The sequence ends at a step $\b s$ if $j_{\b s}=j$; set $\b s=\infty$ if this situation is not reached. Since $\eta$ matches every player in $I^*$ to a player in $J^*$, and $\eta'$ matches every player in $I^*\sm\{i\}$ to a player in $J^*\sm\{j\}$, it follows by induction that for every $s=1,\ldots,\b s$, we have that $i_s\in I^*\sm\{i\}$ and $j_s\in J^*$, with $j_s\in J^*\sm\{j\}$ for $s<\b s$. In particular, the sequence is well defined ($i_s,j_s\neq \emptyset$ for $s\leq \b s$).

Another inductive argument now shows that for every $s=0,\ldots,\b s$, all players $i_0,j_0,\ldots,i_s,j_s$ are distinct. To prove the induction step of this claim, note that by the inductive hypothesis all terms in the sequence $j_0,\ldots,j_{s-1}$ are distinct, and $\eta'$ induces a one-to-one matching from $j_0,\ldots,j_{s-1}$ to $i_1,\ldots,i_s$, so all terms in the latter sequence must be distinct. We argued that $i_1,\ldots,i_s\in I^*\sm\{i\}$, so all terms of the sequence $i_0,\ldots,i_s$ are distinct. Since $\eta$ induces a one-to-one matching from $i_0,\ldots,i_s$ to $j_0,\ldots,j_s$, all terms in the latter sequence are also distinct.

As $I^*$ is finite, the sequence ends at a finite step $\b s$, and $j_{\b s}=j$. The fact that $(v',\eta')$ is an $ij$-rematching under $v$ implies that
\bes
v_{i_{s+1}}+v_{j_s}=a_{i_{s+1}j_s} \text{ for } s=0,\ldots,\b s-1.
\ees
It follows that $i_0=i,\ldots,i_{\b s}=\eta(j)$ defines a rematching chain under $v$.

To prove the ``if'' part, consider a rematching chain $(i_s)_{s=0}^{\b s}$ under $v$ contained in $I^*$ with $i_0=i$ and $i_{\b s}=\eta(j)$. Define the matching $\eta'$ such that: (1) $\eta'$ matches $i_{s+1}$ with $\eta(i_s)$ for $s=0,1,\ldots,\b s-1$; (2) $\eta'(k)=\eta(k)$ for $k\in N^*\sm (\{i_0,\ldots,i_{\b s}\}\cup\{\eta(i_0),\ldots,\eta(i_{\b s})\})$; (3) $\eta'$ restricts to the efficient matching of the single-match game $\Gamma_{ij}$. Let $v'$ be given by (1) $v'_k=v_k$ for all $k\in N^*\sm\{i,j\}$; (2) $v'_k=\omega_k(\Gamma_{ij})$ for all players $k$ in the single-match game $\Gamma_{ij}$. By construction, $(v',\eta')$ is an $ij$-rematching under $v$, so $ij\in\R(v)$.

For the final claim, the ``only if'' part yields a rematching chain $i_0=i,\ldots,i_{\b s}=\eta(j)$ under $v$. If $i'\in \{i_0,\ldots,i_{\b s}\}$, the truncated chain ending at $i'$ is a rematching chain under $v$; otherwise, $v_{i'}+v_j=a_{i'j}$ and $j=\eta(i_{\b s})$ imply that $i_0,\ldots,i_{\b s},i'$ is a rematching chain under $v$. In either case, the ``if'' part yields $i\eta(i')\in\R(v)$.
\end{proof}

\begin{proof}[Proof of Lemma~\ref{lemstable}]
By feasibility, $v^\eps_j=v_j-\eps$ for every $j\in J^*$ such that $ij\in\R(v)$, and $v^\eps_k=v_k$ for all other players $k\in J\cup U$. Fix $\eps>0$ smaller than each of the following quantities:
\begin{enumerate}[(a)]
\item $v_j$ for all $j\in J^*$ such that $ij\in\R(v)$;
\item $v_j-a_{uj}$ for all $j\in J^*$ such that $ij\in\R(v)$ and all $u\in U\cap I$;
\item $v_{i'}+v_j-a_{i'j}$ for all $(i',j)\in I^*\times J^*$ such that $v_{i'}+v_j>a_{i'j}$.
\end{enumerate}
The quantities in (a) and (b) are positive by hypothesis. We verify the conditions of Lemma~\ref{lemma1} for $v^\eps$.

The payoff profile $v^\eps$ is feasible by construction. Its components are nonnegative: $v^\eps_{i'}\geq v_{i'}\geq0$ for $i'\in I$, while for $j\in J$, either $v^\eps_j=v_j\geq0$ or $ij\in\R(v)$ and $v^\eps_j=v_j-\eps>0$ by (a).

It remains to verify that $v^\eps_{i'}+v^\eps_j\geq a_{i'j}$ for all $(i',j)\in I\times J$. Since $v\in\S$, this holds whenever $v^\eps_{i'}+v^\eps_j\geq v_{i'}+v_j$, which is the case unless $ij\in\R(v)$ and either $i'\in U$ or $i\eta(i')\notin\R(v)$. For such a pair, $v^\eps_{i'}+v^\eps_j=v_{i'}+v_j-\eps$. If $i'\in U$, then $v_{i'}=0$, and (b) yields $v_j-\eps>a_{i'j}$. If $i'\in I^*$, then $v_{i'}+v_j>a_{i'j}$, since otherwise Lemma~\ref{lemchain} would imply $i\eta(i')\in\R(v)$. By (c), we have $v_{i'}+v_j-\eps>a_{i'j}$. Hence, $v^\eps\in\S$.

Finally, $v^\eps\geq_I v$ by construction, and $v^\eps_i=v_i+\eps$ because $i\eta(i)\in\R(v)$.
\end{proof}

\begin{proof}[Proof of Lemma~\ref{lemmeet}]
Let $w$ denote the meet in the statement. The set of stable payoffs $\t w$ with $\t w\geq_I v$ and $\t w_i\geq t_i$ contains $\b v^I$, so $w$ is stable. Since ${\textstyle\bigwedge}^{I}$ is determined componentwise on side $I$, we have $w\geq_I v$ and $w_i\geq t_i$, so $w$ is the $\geq_I$-least element of this set.

We first show that $ij\in\R(w)$ and $w_i=t_i$ for every $j\in J^*$ such that $w_j<v_j$. Fix such a player $j$. For every $i'\in I^*$ such that $i'j\in\R(w)$, Lemma~\ref{lemslack} yields $w_{i'}+w_j=M_{i'j}\geq v_{i'}+v_j$, and hence
\bes
w_{i'}-v_{i'}\geq v_j-w_j>0.
\ees
Since $v$ is stable, it follows that $w_{i'}>v_{i'}\geq0$ and $w_{i'}>v_{i'}\geq a_{i'u}$ for all $u\in U\cap J$. Thus, $w$ and $j$ satisfy the hypothesis of the symmetric version of Lemma~\ref{lemstable}. 

For all sufficiently small $\eps>0$, the payoff $w^\eps$ obtained from $w$ by transferring $\eps$ from every $i'\in I^*$ such that $i'j\in\R(w)$ to $\eta(i')$ is therefore stable. By the displayed inequality, $w^\eps\geq_I v$ for $\eps\leq v_j-w_j$, and $w>_I w^\eps$ by construction. Since $w$ is the $\geq_I$-least stable payoff that $\geq_I$-dominates $v$ and assigns $i$ at least $t_i$, we have $w^\eps_i<t_i\leq w_i$ for all such $\eps$. The payoff of $i$ thus decreases under the perturbation, so $ij\in\R(w)$ and $w^\eps_i=w_i-\eps$. Hence, $w_i-\eps<t_i\leq w_i$ for all sufficiently small $\eps>0$, which implies $w_i=t_i$.

If $w_i>t_i\geq v_i$, then $w_{\eta(i)}<v_{\eta(i)}$ by feasibility, and the preceding step applied to $j=\eta(i)$ yields $w_i=t_i$, a contradiction. Hence, $w_i=t_i$.

Finally, Lemma~\ref{lemslack} and $w\geq_I v$ imply that $w_j\leq\min(v_j,M_{ij}-t_i)$ for every $j\in J^*$. Equality holds if $w_j=v_j$. If $w_j<v_j$, then $ij\in\R(w)$ by the first step, so $w_j=M_{ij}-w_i=M_{ij}-t_i$ by Lemma~\ref{lemslack}. Hence, $w_j=F_j^{i,t_i}(v)$ for all $j\in J^*$. Since both payoffs are feasible, $w=F^{i,t_i}(v)$.
\end{proof}

\begin{proof}[Proof of Lemma~\ref{thmFiprops}]
By \eqref{Ficlosed}, $F_i^i(v)$ is a minimum of maxima of weakly increasing functions of $(v_{i'})_{i'\in I^*}$, as $v_j=a_{\eta(j)j}-v_{\eta(j)}$ for $j\in J^*$. Moreover, $F_{i'}^i(v)=\max(v_{i'},F_i^i(v)-M_{i\eta(i')}+a_{i'\eta(i')})$ for $i'\in I^*$ by \eqref{Ficlosed2}. Hence, $F^i$ is isotone. Fix $v\in\S$, and write $t_i:=\u t_i(v)$ and $w:=F^i(v)$.

Lemma~\ref{lemmeet} yields $w\in\S$. By Definition~\ref{defnFidelta} and Lemma~\ref{lemslack}, $w\geq_I v$, with equality if and only if $t_i=v_i$, that is, if and only if $i\notin\I(v)$. This proves part (i).

For part (ii), choose $j$ attaining the minimum in \eqref{Ficlosed}. Then, $t_i\geq M_{ij}-v_j$, so $w_j=M_{ij}-t_i$ by \eqref{FiclosedJ} and $ij\in\R(w)$ by Lemma~\ref{lemslack}. Since $w_i=t_i\geq\theta_{ij}$, it follows that $i\notin\I(w)$. Conversely, as argued before Definition~\ref{defnFi}, every $\t w\in\S^{**i}$ with $\t w\geq_I v$ satisfies $\t w_i\geq t_i$, and Lemma~\ref{lemmeet} yields $\t w\geq_I w$. Thus, $w$ is the $\geq_I$-least element of $\{\t w\in\S^{**i}\mid \t w\geq_I v\}$ and coincides with the meet of this set.

We next prove part (iv), on which part (iii) relies. Consider a player $j\in J^*$ with $w_j<v_j$. Then, $w_j=M_{ij}-t_i$ by \eqref{FiclosedJ}, so $ij\in\R(w)$ by Lemma~\ref{lemslack} and $t_i>M_{ij}-v_j$. Since $t_i\leq\max(M_{ij}-v_j,\theta_{ij})$ by \eqref{Ficlosed}, it follows that $w_i=t_i\leq\theta_{ij}$, and Lemma~\ref{lemasym} yields $w_j\geq\omega_j(\Gamma_{ij})$. Hence, $j\notin\J(w)$.

For part (iii), fix $j\in J^*\sm\J(v)$. If $w_j<v_j$, then $j\notin\J(w)$ by part (iv). If $w_j=v_j$, there exists $i'\in I^*$ such that $i'j\in\R(v)$ and $v_j\geq\omega_j(\Gamma_{i'j})$. Since $w\geq_I v$ and $w_j=v_j$, the symmetric version of the observation following Lemma~\ref{lemslack} yields $i'j\in\R(w)$. Then, $w_j=v_j\geq\omega_j(\Gamma_{i'j})$ implies $j\notin\J(w)$.
\end{proof}

\begin{proof}[Proof of Theorem~\ref{thmfinite}]
Identify every $v\in \S$ with its restriction $(v_{i'})_{i'\in I^*}\in\Real^{I^*}$, and let $G:=F^I$. Since $v_j=a_{\eta(j)j}-v_{\eta(j)}$ for $j\in J^*$, formulae \eqref{Ficlosed} and \eqref{Ficlosed2} express the payoff of each player in $I^*$ under $F^i(v)$ via minima and maxima of terms of the form $v_{i'}+c$ or $c$, where $i'\in I^*$ and $c$ is a constant. Compositions preserve this property. Hence, $G$ is continuous, and for every $i\in I^*$, there is a finite set $\A_i$ of functions $f_i:\Real^{I^*}\fto\Real$ of this form such that $G_i(v)\in\{f_i(v)\mid f_i\in\A_i\}$ for all $v\in\S$.

For every $v\in\S$, the sequence $(G^{(z)}(v))_{z\geq 0}$ is bounded above by $\b v^I$ and, by Lemma~\ref{thmFiprops}.(i), weakly increasing with respect to $\geq_I$. Hence, it converges to a payoff $w(v)\in\S$, which is a fixed point of $G$ by continuity.

Consider a fixed point $w\in\S$ of $G$. Fix $i\in I^*$ and $f_i\in\A_i$ with $f_i(w)\neq w_i$. Since $G_i(w)=w_i$, continuity implies that $f_i(v)\neq G_i(v)$ for all $v\in\S$ sufficiently close to $w$. The sets $\A_i$ are finite, so there exists $\eps_w>0$ such that this conclusion holds for all such $i$ and $f_i$ and every $v$ in the set
\bes
B_w:=\{v\in\S\mid\norm{v-w}<\eps_w\},
\ees
where $\norm{\cdot}$ denotes the sup norm on $\Real^{I^*}$. Hence, for all $i\in I^*$ and $v\in B_w$, we have $G_i(v)=f_i(v)$ for some $f_i\in\A_i$ with $f_i(w)=w_i$, so $G_i(v)-w_i=f_i(v)-f_i(w)$ and
\be\label{eq:select}
G_i(v)-w_i\in\{0\}\cup\{v_{i'}-w_{i'}\mid i'\in I^*\}.
\ee

Fix $v\in B_w$. By \eqref{eq:select}, $\norm{G(v)-w}\leq\norm{v-w}$ and $G(v)\in B_w$. It follows by induction on $z$ that every $I^*$ coordinate of $G^{(z)}(v)-w$ is either zero or an $I^*$ coordinate of $v-w$, and thus takes at most $m+1$ values. As the iterates are weakly increasing, the payoff of each player in $I^*$ changes at most $m$ times, so at most $m^2$ sweeps change the payoff profile. Thus, $G^{(z)}(v)=G^{(m^2)}(v)$ for all $z\geq m^2$.

For every $v\in\S$, since $G^{(z)}(v)$ converges to $w(v)$, there exists an integer $z(v)$ such that $G^{(z(v))}(v)\in B_{w(v)}$. By the preceding argument, the process starting at $v$ terminates within $z(v)+m^2$ sweeps.

To obtain a uniform bound, note that by continuity of $G^{(z(v))}$, there exists $\rho_v>0$ such that $G^{(z(v))}(v')\in B_{w(v)}$ for all $v'\in\S$ with $\norm{v'-v}<\rho_v$. For all such $v'$, the preceding argument implies that $G^{(z(v)+m^2)}(v')$ is a fixed point of $G$. By compactness of $\S$, finitely many of the open balls of radius $\rho_v$ centered at $v\in\S$ cover $\S$. Let $Z$ be the maximum of $z(v)+m^2$ over the centers $v$ of these balls. Then, $G^{(Z)}(v')$ is a fixed point of $G$ for every $v'\in\S$, so $G^{(z)}(v')=G^{(Z)}(v')$ for all $z\geq Z$.
\end{proof}

\begin{proof}[Proof of Corollary~\ref{lemFIclosedKccs}]
The operator $\Phi^I=(F^I)^{(Z)}$ is a finite composition of the operators $F^i$ for $i\in I^*$, each of which is isotone by Lemma~\ref{thmFiprops}. Hence, $\Phi^I$ is isotone. 
Moreover, $F^I$ is continuous (see the proof of Theorem~\ref{thmfinite}), and  so is $\Phi^I=(F^I)^{(Z)}$.\fn{The same argument establishes that $F^i$ and $\Phi^I$ are nonexpansive in the sup norm.}

For part (i), write $w:=\Phi^I(v)$. Theorem~\ref{thmfinite} yields $F^I(w)=(F^I)^{(Z+1)}(v)=w$. Since each player-targeted operator weakly increases the profile with respect to $\geq_I$ by Lemma~\ref{thmFiprops}.(i), every intermediate payoff in this sweep equals $w$. Therefore, $F^{i_q}(w)=w$ for each $q$, implying $i_q\notin\I(w)$ by the same lemma, so $w\in\S^{**I}$.

For part (ii), $\Phi^I(v)\geq_I v$ follows by iteration of Lemma~\ref{thmFiprops}.(i). If $\I(v)=\emptyset$, then $F^i(v)=v$ for all $i$, so $\Phi^I(v)=v$. Conversely, equality implies $v\in\S^{**I}$ by part (i).

Part (iii) follows from $mZ$ applications of Lemma~\ref{thmFiprops}.(iii). Part (iv) follows from parts (i) and (iii): if $v\in\S^{**J}$, then $\J(\Phi^I(v))=\emptyset$, so $\Phi^I(v)\in\S^{**I}\cap\S^{**J}=\S^{**}$.
\end{proof}

\begin{proof}[Proof of Lemma~\ref{lemFIclosedKq}]
Let $w:=\bigwedge^I X\in\S$. For every $x\in X$, we have $x\geq_I w$, so Corollary~\ref{lemFIclosedKccs}.(ii) and isotonicity of $\Phi^I$ yield $x=\Phi^I(x)\geq_I\Phi^I(w)$. Since $w$ is the $\geq_I$-greatest lower bound of $X$, it follows that $w\geq_I\Phi^I(w)$. By the same corollary, $\Phi^I(w)\geq_I w$, so $w=\Phi^I(w)\in\S^{**I}$.
\end{proof}

\begin{proof}[Proof of the second statement of Theorem~\ref{thmcont}]
If $v\in\S^{**}$, then $v$ is a fixed point of every $F^i$ and $F^j$ by Lemma~\ref{thmFiprops}.(i) and its symmetric version, and hence is a fixed point of $F^J\circ F^I$.

Conversely, suppose that $F^J(F^I(v))=v$, and write $w:=F^I(v)$. If $i\in\I(v)$, then $F_i^i(v)=\u t_i(v)>v_i$ by Definition~\ref{defnFi} and the discussion preceding it. Let $v'$ denote the payoff to which $F^i$ is applied in the sweep defining $w$. By Lemma~\ref{thmFiprops}.(i), $v'\geq_I v$ and $w\geq_I F^i(v')$, and isotonicity of $F^i$ yields $w_i\geq F_i^i(v')\geq F_i^i(v)>v_i$. Thus, $i$'s payoff must strictly decrease at some application of a player-targeted operator $F^j$ in the sweep defining $F^J(w)=v$. By the symmetric version of Lemma~\ref{thmFiprops}.(iv), $i$ has no legitimate objection to the resulting payoff, and by that of part (iii), she has none after the remaining applications either. Thus, $i\notin\I(v)$, a contradiction.

Therefore, $\I(v)=\emptyset$, implying $w=v$ and $F^J(v)=v$. As in the proof of Corollary~\ref{lemFIclosedKccs}.(i), we conclude that $v\in\S^{**J}$. Hence, $v\in\S^{**}$.
\end{proof}

\begin{proof}[Proof of Lemma~\ref{lemgp}]
Consider a demand round and a profile of demands $v$ for which the maximum gap $g$ is positive. Let $G$ be the network formed by links between pairs that achieve the maximum gap $g$. We argue that $G$ cannot have cycles. Suppose that $G$ contains a cycle $(i_1,j_1,\ldots,i_{\b s},j_{\b s})$, and let $C$ denote the set of players in the cycle. The matchings formed by the pairs $(i_1,j_1),\ldots,(i_{\b s},j_{\b s})$ and $(i_2,j_1),\ldots,(i_1,j_{\b s})$ each generate total value $\sum_{k\in C}v_k+\b s g$. Every matching of $C$ contains at most $\b s$ pairs, each with gap at most $g$. Since demands are nonnegative and $g>0$, its total value is at most $\sum_{k\in C}v_k+\b s g$. Hence, both matchings are efficient for the coalition $C$, contradicting uniqueness. Since $G$ has no cycles, there exists a node with a single link in $G$. Without loss of generality, assume that $j\in J$ has a single link, to some $i\in I$.

We   show that $i$ is matched at the first step of the round. This step implements a maximum-cardinality matching among the links of $G$. If $i$ were left unmatched at this step, then so would be $j$, whose only link in $G$ is to $i$; the matching could then be augmented by the pair $(i,j)$, contradicting maximum cardinality. Hence, $i$ is matched at the first step and receives the payoff $v_i+g/2$ in this round.

Let $g'$ denote the maximum gap strictly smaller than $g$ across all pairs of players present in the round (with $g'=-\infty$ if no such pair exists). Suppose player $i$ deviates by increasing her demand to $v_i+\eps$, where $0<\eps<\min(g,g-g')$. Under the deviation, the gaps of all pairs involving $i$ decrease by $\eps$, while all other gaps remain unchanged. In particular, every pair involving $i$ that achieved the gap $g$---the pair $(i,j)$ among them---now has gap $g-\eps$, and every other pair has gap at most $g'<g-\eps$ or equal to $g$.

If every link of $G$ involves $i$, then the maximum gap after the deviation is $g-\eps>0$, achieved only by pairs involving $i$, so $i$ is matched at the first step at the gap $g-\eps$. Otherwise, the first step implements a maximum-cardinality matching among the links of $G$ not involving $i$, which leaves $i$ and $j$ unmatched; by maximum cardinality, no pair of players remaining after this step achieves the gap $g$. At the next step, the maximum gap among the remaining players is $g-\eps$: the pair $(i,j)$ achieves it, and every remaining pair not involving $i$ has gap at most $g'<g-\eps$. By the choice of $\eps$, all pairs with gap $g-\eps$ share the node $i$, so a maximum-cardinality matching of such pairs consists of a single pair involving $i$, and $i$ is matched at this step.

In either case, $i$ is matched in the same round at the gap $g-\eps$, receiving the payoff $v_i+\eps+(g-\eps)/2=v_i+g/2+\eps/2>v_i+g/2$. The deviation is therefore profitable for $i$, a contradiction.
\end{proof}

\begin{proof}[Proof of Lemma~\ref{lemgp'}]
Consider a no-delay equilibrium in which player demands are given by a vector $v$, and a matching $\mu$ is implemented in the first demand round. Let $\t v$ denote the payoffs in this equilibrium. By Lemma~\ref{lemgp}, we have that $v_i+v_j\geq a_{ij}$ for all pairs $(i,j)\in I\times J$. Furthermore, whenever $\mu(i)=j$ for some $(i,j)\in I\times J$, it must be that $v_i+v_j=a_{ij}$, $\t v_i=v_i$ and $\t v_j=v_j$.

Let $I'$ and $J'$ denote the sets of players in $I$ and $J$, respectively, matched under $\mu$, and $U'$ the set of players not matched under $\mu$. The arguments above establish that
\be\label{stab10}
\t v_i+\t v_j\geq a_{ij}, \quad \forall i\in I', j\in J'.
\ee

By the definition of a no-delay equilibrium, we have that either $U'\subseteq I$ or $U'\subseteq J$, so $\t v_k=0$ for $k\in U'$. Suppose that $U'\subseteq I$, and thus $I'=I\sm U'$ and $J'=J$. If for some $i\in U'$ and $j\in J$, $v_j<a_{ij}$, then player $i$ can demand $(a_{ij}-v_j)/2$, which guarantees that her match with $j$ has positive gap, and no match excluding $i$ has a positive gap. Then, $i$ would be matched ``first'' in the round and receive a positive payoff, a contradiction. It follows that if $U'\subseteq I$, then
\be\label{stab11}
\t v_i+\t v_j=v_j\geq a_{ij}, \quad \forall i\in U', j\in J.
\ee
Conditions \eqref{stab10} and \eqref{stab11} imply that $\t v$ is a stable payoff in this case. A symmetric argument leads to the same conclusion in the case $U'\subseteq J$.

By Lemma~\ref{lemma1}, we have that $\sum_{k\in N}\t v_k=\sum_{i\in I^*} a_{i\eta(i)}$. As $\sum_{k\in N}\t v_k=\sum_{i\in I: \mu(i)\neq\emptyset} a_{i\mu(i)}$, and $\eta$ is the unique efficient matching, it must be that $\mu=\eta$.
\end{proof}

\begin{proof}[Proof of Theorem~\ref{mainnon}]
For fixed $(\d,\beta)$, consider a subgame perfect equilibrium satisfying the three refinements in which first-round demands are given by $v$. The proof of Lemma~\ref{lemgp'} establishes that the equilibrium implements the efficient matching $\eta$, and yields stable payoffs $\t v$ given by $\t v_k=v_k$ for $k\in N^*$ and $\t v_k=0$ for $k\in U$. By Lemma~\ref{lemgp}, the equilibrium demands $v$ must satisfy $v_i+v_j\geq a_{ij}$. It follows that $v_i+v_{\eta(i)}=a_{i\eta(i)}$ for all $i\in I^*$.

Fix a player $i\in I^*$, and consider a deviation for this player to demanding $v'_i>v_i$ in the first round.
Let $v'=(v_i',v_{-i})$ denote the new profile of demands and $\mu$ the resulting matching in that round. 
 We have that $v'_i+v_j>v_i+v_j\geq a_{ij}$ for all $j\in J$, so player $i$ is not matched under $\mu$. Under $v'$, all matches have zero gap and form at the first step of the round, since a maximum-cardinality matching leaves no zero-gap pair among the remaining players.

To understand how the set of matched players differs under $\eta$ and $\mu$, construct the following chain of nodes. Let $i_0=i$, $j_0=\eta(i_0)$, and for $s\geq 0$, define recursively $i_{s+1}=\mu(j_s)$ and $j_{s+1}=\eta(i_{s+1})$, ending at the first step $\b s$ where either (i) $\mu(j_{\b s})=\emptyset$ or (ii) $\eta(i_{\b s+1})=\emptyset$. The chain can never revisit a node, and thus must end in a finite number of steps (resulting in one of the two cases). If the first instance of revisiting a node were $i_x=i_y\in I$ for $x<y$, then $x\geq 1$,\fn{It is not possible that $x=0$ because $i=i_0=i_y=\mu(j_{y-1})$ leads to $\mu(i)=j_{y-1}\neq \emptyset$.} and $j_{x-1}=\mu(i_x)=\mu(i_y)=j_{y-1}$, contradicting the fact that $i_x$ is the first revisited node. A similar contradiction obtains if the chain were to revisit a node in $J$ first.

If the chain ends at step $\b s$, all players in the set $\{i_0,j_0,\ldots,i_{\b s},j_{\b s}\}$ are matched under $\eta$, and hence are not contained in $U$. Moreover, $ij_{\b s}\in \R(\t v)$. Indeed, for $0\leq s\leq \b s-1$, we have that $\t v_{i_{s+1}}=v_{i_{s+1}}=v'_{i_{s+1}}$ and $\t v_{j_s}=v_{j_s}=v'_{j_s}$. Lemma~\ref{lemgp} implies that $v_{i_{s+1}}+v_{j_s}\geq a_{i_{s+1}j_s}$, while $i_{s+1}=\mu(j_s)$ leads to $v'_{i_{s+1}}+v'_{j_s}\leq a_{i_{s+1}j_s}$. It follows that $\t v_{i_{s+1}}+\t v_{j_s}=a_{i_{s+1}j_s}$. Thus, $i_0,\ldots,i_{\b s}$ is a rematching chain under $\t v$, and Lemma~\ref{lemchain} implies that $ij_{\b s}\in \R(\t v)$.


Suppose first that the chain ends in case (i), so $\mu(j_{\b s})=\emptyset$.
 Then, $i$ and $j_{\b s}$ are matched under $\eta$, but not under $\mu$. Consider the matching $\hat\mu$ that leaves only $i_0$ and $j_0$ in $N^*$ unmatched and implements all other matches under $\eta$. For the profile of demands $v'$, every pair matched under $\hat\mu$ achieves the maximum gap, and $\hat\mu$ contains $m-1$ matches. Since $\mu$ leaves the opposite-side players $i$ and $j_{\b s}$ unmatched, it contains at most $m-1$ matches. The maximum-cardinality requirement of the matching procedure therefore implies that $\mu$ contains exactly $m-1$ matches. The matching $\hat\mu$ matches $2(m-1)$ players in $N^*$, so the tie-breaking rule in favor of players in $N^*$ requires that $\mu$ do so as well. As $\mu$ contains $m-1$ matches, every player matched under $\mu$ belongs to $N^*$: $\mu$ does not match any player in $U$, and $i$ and $j_{\b s}$ are the only players matched under $\eta$ but not under $\mu$.

We have thus established that the set of players not matched by $\mu$---and continuing to play in the bargaining phase---is given by $\Gamma_{ij_{\b s}}=\{i,j_{\b s}\}\cup U$. For the deviation from $v_i$ to $v'_i$ not to be profitable for $i$, it must be that
\be\label{dev8}
v_i=\t v_i\geq \beta\d\omega^{\d}_i(\Gamma_{ij_{\b s}}).
\ee

Suppose next that the chain ends in case (ii), so $\eta(i_{\b s+1})=\emptyset$. This means that $j_{\b s}\notin U$ and $i_{\b s+1}\in U$. Since $i_{\b s+1}=\mu(j_{\b s})$, we have that $v'_{j_{\b s}}\leq a_{i_{\b s+1}j_{\b s}}$, which in combination with $\t v_{j_{\b s}}=v_{j_{\b s}}=v'_{j_{\b s}}$, leads to
\be\label{dev9}
\t v_{j_{\b s}}\leq a_{i_{\b s+1}j_{\b s}}.
\ee

Consider now a sequence $(\d,\beta)\fto (1,1)$ and an associated sequence of equilibria satisfying the three refinements in which players demand $v=v(\d,\beta)$ in the first round, and the corresponding payoff profiles---denoted $\t v(\d,\beta)$ to make the dependence on the frictions explicit---converge to a limit denoted by $\hat v$. Since $\S$ is closed, $\hat v\in \S$. We need to prove that $\I(\hat v)=\emptyset$ and $\J(\hat v)=\emptyset$.

Fix $i\in I^*$, and assume that $v'_i$ in the arguments above is given by $v'_i=v_i+1$. 
Since only finitely many matchings $\mu$ are possible, the sequence $(\d,\beta)$ admits a subsequence along which $\mu$ is constant, and hence so is the chain $\{i_0,j_0,\ldots,i_{\b s},j_{\b s}\}$ associated with $i$'s deviation. In case (i), taking the limit in \eqref{dev8} over the subsequence, we obtain $\hat v_i\geq \omega_i(\Gamma_{ij_{\b s}})$.

In case (ii), taking the limit in \eqref{dev9} over the subsequence, we obtain $\hat{v}_{j_{\bar s}}\leq a_{i_{\bar s+1}j_{\bar s}}$, where $i_{\bar s+1}\in U\cap I$. If $\omega_i(\Gamma_{ij_{\bar s}})>\hat{v}_i$, then \eqref{Ufloor}, whose derivation uses only stability of the payoff and this inequality, would yield $\hat v_{j_{\bar s}}-a_{i_{\bar s+1}j_{\bar s}}>0$, a contradiction. Hence, $\hat{v}_i\geq \omega_i(\Gamma_{ij_{\bar s}})$.

The membership $ij_{\b s}\in \R(\t v(\d,\beta))$ holds at every point of the subsequence, and is supported by the same rematching chain. The binding stability constraints along the chain are preserved in the limit, so $ij_{\b s}\in \R(\hat v)$. In both cases, we conclude that $i\notin \I(\hat v)$.

We have established that $\I(\hat v)=\emptyset$. An analogous argument shows that $\J(\hat v)=\emptyset$.
\end{proof}

\begin{proof}[Proof of Lemma~\ref{lem:positive}] 
To prove the first statement, fix $v\in\S^{**}$ ($\S^{**}\neq\emptyset$ by Theorem~\ref{thmcont0}). We show that $v$ is a limit of elements of $\S^{**}$ that assign positive payoffs to all players in $N^*$. If $v_k>0$ for all $k\in N^*$, there is nothing to prove.
  Otherwise, we may assume by symmetry that $v_i=0$ for some $i\in I^*$.

Since $v\in \S^{**}$, $i\in I^*$ and $v_i=0$, there exists a rematching chain $i,\ldots,i'$ under $v$ such that $\omega_i(\Gamma_{i\eta(i')})=0$. If $i$ were the only element of $I$ in  $\Gamma_{i\eta(i')}$, then $\omega_i(\Gamma_{i\eta(i')})>0$. 
Hence, $U\neq\emptyset$ and $U\subset I$. 

If $v_j=0$ for some $j\in J^*$, we would similarly conclude that $U\neq\emptyset$ and $U\subset J$, contradicting $U\subset I$ and $I\cap J=\emptyset$. Hence, $v_j>0$ for all $j\in J$.

Define
\beas
I^0=\{i\in I^*\mid v_i=0\},\quad 
J^0=\bigcup_{i\in I^0}\{j\in J^*\mid ij\in \R(v)\}.
\eeas
For $\eps>0$, let $w\in \F$ be the payoff profile given  by $w_{\eta(j)}=v_{\eta(j)}+\eps$ and $w_j=v_j-\eps$ for all $j\in J^0$, and $w_k=v_k$ for all remaining players $k$.

For small enough $\eps>0$, we have $w\in \S$. Feasibility holds by construction. Moreover, $w_{i'}\geq v_{i'}\geq0$ for all $i'\in I$ and $w_j\geq v_j-\eps>0$ for all $j\in J$. Consider next pairs $(i',j)\in I^*\times J^*$. The sum $w_{i'}+w_j$ falls below $v_{i'}+v_j$ only if $j\in J^0$ and $\eta(i')\notin J^0$, so such a pair blocks $w$ for small $\eps$ only if, in addition, $v_{i'}+v_j=a_{i'j}$. Since $j\in J^0$, there exists $i''\in I^0$ with $i''j\in\R(v)$, and Lemma~\ref{lemchain} yields $i''\eta(i')\in\R(v)$. Hence, $\eta(i')\in J^0$, a contradiction. 

Since $U\subset I$, the only stability conditions of Lemma~\ref{lemma1} left to verify involve pairs $(u,j)\in U\times J$ with $v_u+v_j=a_{uj}$.
For such a pair, $v_j=a_{uj}$, and $w_u+w_j<a_{uj}$ requires $w_j<v_j$, so $j\in J^0$. Then, there exists a rematching chain
 $i'=i_0,\ldots,i_{\b s}=\eta(j)$ under $v$ with $v_{i'}=0$. However, this would imply there exists a  matching $\mu$ that matches the pairs $(\eta(i_0),i_1),\ldots,(\eta(i_{\b s-1}),i_{\b s})$ as well as $(u,j)$, and agrees with $\eta$ for all remaining players different from $i_0$. Since $v_{i_0}=0$, $\mu$ generates the same total value as $\eta$, contradicting the uniqueness of the efficient matching. Therefore, $w\in \S$.

If $j\in J^0$, then $i'j\in \R(v)$ for some $i'\in I^0$. Since $v$ is stable and $v_{i'}=0$, we have that $v_j\geq \max_{u\in U} a_{uj}$ and $v_j\geq a_{i'j}$. In any single-match game satisfying the assumption that every coalition has a unique efficient matching, every player's $\S^*$ payoff is smaller than the maximum match value in that game. Thus, $v_j>\omega_j(\Gamma_{i'j})$. But $i'j\in \R(v)$ and $i'\in I^0$ imply that $i'j\in \R(w)$ (this follows via Lemma~\ref{lemchain}, noting that any rematching chain under $v$ with endpoints $i'$ and $\eta(j)$ is preserved under the perturbed payoffs $w$). For $\eps\leq v_j-\omega_j(\Gamma_{i'j})$, we have that $w_j=v_j-\eps\geq \omega_j(\Gamma_{i'j})$, and hence $j\notin \J(w)$.

Consider next a $j\in J\sm J^0$. Then, $v_j=w_j$. As $j\notin \J(v)$, there exists $i'\in I^*$ such that $i'j\in \R(v)$ and $v_j\geq \omega_j(\Gamma_{i'j})$. Since $v\geq_J w$ and $v_j=w_j$, the symmetric version of the observation following Lemma~\ref{lemslack} yields $i'j\in \R(w)$. Hence, $j\notin \J(w)$.

We conclude that $\J(w)=\emptyset$, so $w\in \S^{**J}$.

Now let $w'=\Phi^I(w)$. Corollary~\ref{lemFIclosedKccs}.(iv) implies that $w'\in \S^{**}$. By construction, $w_i>0$ for all $i\in I^*$: each $i\in I^0$ satisfies $i\eta(i)\in \R(v)$, so $\eta(i)\in J^0$ and $w_i=\eps$, whereas $w_i\geq v_i>0$ for $i\in I^*\sm I^0$. Then, $w'\geq_I w$ implies $w'_i>0$ for all $i\in I^*$. Moreover, applying the argument from the beginning of the proof to $w'$, $U\subset I$ implies $w'_j>0$ for all $j\in J^*$. 

Hence, $w'_k>0$ for all $k\in N^*$. By Corollary~\ref{lemFIclosedKccs}, $\Phi^I$ is continuous. As $\eps\to0$, $w$ converges to $v$, so $w'=\Phi^I(w)$ converges to $\Phi^I(v)=v$ by Corollary~\ref{lemFIclosedKccs}.(ii). This proves the first statement.

To prove the second statement, 
note that the hypothesis implies that for every $i\in I^*$ and $j\in J^*$, $(i,j)$ is the unique  value-maximizing match in $\Gamma_{ij}$. It follows that $\omega_i(\Gamma_{ij}),\omega_j(\Gamma_{ij})>0$. For every 
 $v\in \S^{**}$ and 
 $k\in N^*$,  $k$ does not have a legitimate objection to $v$, so there exists a residual pair $ij\in\R(v)$ involving $k$ with $v_k\ge \omega_k(\Gamma_{ij})$. Then, $\omega_k(\Gamma_{ij})>0$ implies that $ v_k>0$.
\end{proof}

\begin{proof}[Proof of Theorem~\ref{thmconverse}]
Fix $\beta<1$, and consider $v\in \S^{**}$ with $v_k>0$ for all $k\in N^*$. For $\d$ sufficiently close to 1, we construct an SPE in which players' demands in the first demand round are given by $v$, and the efficient matching $\eta$ is implemented.

Suppose that a player $i\in I$ increases her first-round demand from $v_i$ to  $v'_i>v_i$. If $i\in U$, then the efficient matching is still implemented, and player $i$'s payoff remains zero after the deviation.

Consider next the case $i\notin U$. If it is possible to match $m$ pairs of players (with zero gap), then $U\subset I$ and every such matching covers all of $J^*$. In this case, the tie-breaking rule in favor of players in $N^*$ requires that a matching with this property maximizing the number of matched players in $I^*$ be implemented.

Otherwise, the maximum number of possible matches does not exceed $m-1$. Then, $v\in \S^{**}$ implies that there exists a player $j\in J^*$ such that $ij\in \R(v)$ and $v_i\geq \omega_i(\Gamma_{ij})$. Lemma~\ref{lemchain} yields a rematching chain $i_0=i,i_1,\ldots,i_{\b s}=\eta(j)$ under $v$.
 Following $i$'s deviation, the market maker implements the matches  $i_1\eta(i_0),\ldots,i_{\b s}\eta(i_{\b s-1})$. Furthermore, all remaining matches under $\eta$---$(i',\eta(i'))$ with $i'\in I\sm (\{i_0,i_1,\ldots,i_{\b s}\}\cup U)$---are implemented. The prescribed matching contains exactly $m-1$ matches. Since, in the case under consideration, no matching can contain $m$ matches, it has maximum cardinality. Given that the only players in $N^*$ it does not match are $i$ and $j$, this matching is consistent with the tie-breaking rule in favor of players in $N^*$.

If $m$ pairs are matched, the game ends and player $i$ receives zero. Otherwise, she proceeds to bargaining in $\Gamma_{ij}$ and receives $\beta\d\omega^{\d}_i(\Gamma_{ij})$. Since $v_i\geq \omega_i(\Gamma_{ij})=\lim_{\d\fto 1}\omega^{\d}_i(\Gamma_{ij})$, $v_i>0$ and $\beta<1$, for $\d$ sufficiently close to 1, we have that $v_i>\beta\d\omega^{\d}_i(\Gamma_{ij})$. Hence, this is not a profitable deviation for $i$.

If $i\in I^*$ deviates to demanding $v'_i<v_i$, then $i$ would be matched ``first'' with some $j\in J$ in the demand phase, receiving a payoff strictly smaller than $a_{ij}-v_j$. As $a_{ij}-v_j\leq v_i$ for all $j\in J$, this deviation cannot be profitable for $i$.

Deviations by players in $J$ are handled symmetrically. These strategies are to be followed in every demand round as long as no match forms. We have verified that no player has an incentive to deviate from her first-round demand.

We are left to define behavior in other subgames that may arise in the demand phase following some matches. By the first statement in Lemma~\ref{lem:positive}, 
   each such subgame has a payoff profile in its refined core that assigns positive payoffs to all of its efficiently matched players
  (the assumption that every coalition has a unique efficient matching is inherited by every subgame). We fix one such profile for each set of remaining players, independently of $\d$, and support it with strategies analogous to those specified for the equilibrium path in the first round. Deviations by a single player from this behavior are handled in the same way. For all other profiles of demands submitted in the first round of the subgame, the market maker selects a matching consistent with the rules of the game.\fn{This equilibrium construction satisfies a stronger version of the no-delay refinement that applies recursively in all subgames starting in the demand phase, even though its baseline formulation constrains only first-round play.}

Since the qualifiers ``for $\d$ sufficiently close to 1'' above concern finitely many sets of remaining players, all corresponding statements hold for $\d$ above a uniform threshold $\ud<1$. The one-shot deviation principle then implies that the constructed strategies constitute a subgame perfect equilibrium for $\d>\ud$. The equilibrium satisfies the three refinements by construction.\end{proof}

\end{document}